\documentclass[aps,prd,onecolumn,amsmath,amssymb,nofootinbib,superscriptaddress]{revtex4-2}
\usepackage{graphicx,booktabs,dcolumn,dsfont,adjustbox,xcolor,tikz}
\usepackage[noend]{algpseudocode}
\newcounter{algorithm}
\usepackage[colorlinks=true,linkcolor=blue,citecolor=blue,urlcolor=blue]{hyperref}
\usepackage[capitalise]{cleveref}
\crefname{algorithm}{Algorithm}{Algorithms}\Crefname{algorithm}{Algorithm}{Algorithms}
\crefname{equation}{Eq.}{Eqs.}\Crefname{equation}{Equation}{Equations}
\crefname{figure}{Fig.}{Figs.}\Crefname{figure}{Figure}{Figures}
\crefname{table}{Table}{Tables}\Crefname{table}{Table}{Tables}
\crefname{section}{Sec.}{Secs.}\Crefname{section}{Section}{Sections}
\crefname{subsection}{Sec.}{Secs.}\Crefname{subsection}{Section}{Sections}
\crefname{appendix}{Appendix}{Appendices}\Crefname{appendix}{Appendix}{Appendices}

\newcommand\M{\mathcal{M}}
\newcommand\E{\mathcal{E}}
\newcommand\Pm{\mathcal{W}}
\newcommand\Hm{\mathcal{H}}
\newcommand\Sp{\mathcal{S}}

\newcommand\one{\mathds{1}}
\newcommand{\ket}[1]{\vert #1 \rangle}
\newcommand{\bra}[1]{\langle #1 \vert}
\newcommand{\braket}[1]{\langle #1 \rangle}

\begin{document}

\title{Neural Quantum States for Scalar Lattice Field Theories}

\author{Daniel Kn\"uttel}
\email{daniel.knuettel@ur.de}
\affiliation{Department of Physics, University of Regensburg, 93040 Regensburg, Germany}
\author{Christoph Lehner}
\email{christoph.lehner@ur.de}
\affiliation{Department of Physics, University of Regensburg, 93040 Regensburg, Germany}
\author{Simon Pfahler}
\email{simon.pfahler@ur.de}
\affiliation{Department of Physics, University of Regensburg, 93040 Regensburg, Germany}
\author{Tilo Wettig}
\email{tilo.wettig@ur.de}
\affiliation{Department of Physics, University of Regensburg, 93040 Regensburg, Germany}

\date{\today}
\newcommand\pending[1]{\textcolor{red}{[#1]}}

\begin{abstract}
Lattice field theory allows for systematically improvable nonperturbative calculations in quantum field theories.
However, its standard formulation as a Euclidean path integral suffers from a sign problem for real-time evolution and at nonzero baryon density.
A Hamiltonian formulation with neural quantum states offers a way around this limitation, and we explore it here for a real scalar lattice field theory in $1+1$ dimensions with no, weak, and strong self-interaction.
We first determine the low-lying spectrum by evolving the subspace spanned by several neural quantum states in imaginary time.
The resulting energy levels, with bounds on their systematic errors, agree with exact results and with Euclidean-path-integral computations.
We then evolve a superposition of the two lowest energy eigenstates in real time, where the known evolution allows us to test the a posteriori error bound of variational quantum dynamics.
The bound holds but overestimates the actual error by approximately an order of magnitude, because the residual vector is largely orthogonal to the accumulated error vector.
\end{abstract}

\maketitle

%=====================================================================================================================
\section{\label{sec:intro}Introduction}
In lattice quantum chromodynamics (QCD)~\cite{Wilson:1974sk}, physical quantities are obtained from the Euclidean path integral (EPI), which is evaluated by Monte Carlo importance sampling, and the method thus requires the Euclidean weight to be a probability density.
Whenever the weight acquires a phase, as is the case for real-time evolution and at nonzero baryon density, a sign problem arises~\cite{deForcrand:2010}.
Real-time properties of QCD are therefore, in general, not accessible to this method, with the notable exception of few-particle scattering amplitudes, which can be extracted from the finite-volume spectrum~\cite{Luscher:1991,Hansen:2019}.

While in the EPI formulation both space and time are discretized,
in the Hamiltonian formulation of lattice gauge theories~\cite{Kogut:1975}, space is discretized while time remains continuous.
The theory is then defined by a Hamiltonian that acts on states, and these can be evolved in real time directly by solving the Schr\"odinger equation.
The difficulty in this formulation is the size of the Hilbert space, which grows exponentially with the volume.
This has motivated the development of tensor-network methods~\cite{Banuls:2020,Milsted:2013}, of Hamiltonian truncation~\cite{Rychkov:2015}, and of quantum simulation~\cite{Bauer:2023}.
Neural quantum states (NQS)~\cite{Carleo:2017,Saito:2018,Lange:2024} offer another route.
An NQS is a variational ansatz in which the wave function is represented by a neural network.
Expectation values are estimated by Monte Carlo sampling of field configurations from a probability density that involves the squared modulus of the wave function.
The sampling density is positive also for complex wave functions, so that no sign problem arises.
The evolution of the state in imaginary or real time amounts to an evolution of the network parameters.

NQS have already been applied to lattice gauge theories~\cite{Luo:2021,Luo:2022,Apte:2024,Spriggs:2025,Luo:2023,Rouxinol:2026a,Rouxinol:2026b,Chen:2022,Lin:2024} and to scalar and other continuous-variable field theories~\cite{Rovira:2025,Braga:2026,Bedaque:2026,Martyn:2023,Medvidovic:2023}.
In most cases, only the vacuum state has been determined.
Methods for excited states have been developed mainly for spin systems and for molecules~\cite{Choo:2018,Entwistle:2023,Pfau:2024,Hendry:2025}, and they have been applied to lattice field theories in Refs.~\cite{Bedaque:2026,Park:2026}.
To date, the EPI formulation is the only systematically improvable framework for nonperturbative quantum field theories, and its results come with fully quantified statistical and systematic uncertainties~\cite{FLAG:2024,Aliberti:2025}.
This is the standard that an NQS formulation of lattice QCD must ultimately meet, in particular for quantities such as real-time evolution, for which no cross-check with the EPI is available.
Measured against this standard, two questions must be answered.
The first is whether the energies obtained with NQS can be validated against the EPI approach with fully quantified uncertainties, and the second is whether the error of an NQS real-time evolution can be estimated reliably.

As a first step of such a program, this paper addresses both questions for a real scalar lattice field theory in $1+1$ dimensions, with and without self-interaction and on a single volume with $L=8$ sites.

To validate the energies, we compute the low-lying spectrum of the theory (\cref{sec:ite,sec:energies,sec:ansatz,sec:spectrum}).
To this end, we represent a set of $N$ states by neural networks and evolve them simultaneously in imaginary time, which drives the subspace spanned by these states toward the subspace spanned by the $N$ lowest eigenstates of the Hamiltonian, provided the initial states are generic (\cref{sec:ite}).
The energies are then obtained by diagonalizing the Hamiltonian in the evolved subspace.
This is analogous to the generalized eigenvalue problem (GEVP) in lattice QCD~\cite{Michael:1985,Luscher:1990,Blossier:2009}, with the evolution time in the role of the Euclidean time separation (\cref{sec:gevpqcd}).
For each level we compute a statistical error and a bound on its systematic error that is quadratic in the error of the state (\cref{sec:bounds}).
In the free theory, the excitation energies agree with the exact values.
In two interacting theories, for which no exact solution is known, they agree with an EPI computation.

To find out whether the error of a real-time evolution can be estimated reliably, we evolve a superposition of the two lowest energy eigenstates in real time (\cref{sec:rte}).
The exact evolution of such a state is known, so the actual error of the evolved state can be measured and compared with the standard a posteriori error bound of variational quantum dynamics, i.e., the time integral of the residual of the equation of motion.
The bound turns out to hold but to be too conservative by approximately an order of magnitude.
In order to understand why, we measure the angle between the residual vector and the accumulated error vector and find the two to be largely orthogonal.

%=====================================================================================================================
\section{\label{sec:phi4}Scalar lattice field theory}
The method is tested on a simple interacting lattice field theory involving a real scalar field with a quartic self-interaction in $1+1$ dimensions.
In the Hamiltonian formulation, space is a one-dimensional periodic lattice with $L$ sites $n=0,\dots,L-1$, while time remains continuous.
For simplicity, we assume that $L$ is even.
The system is equivalent to $L$ coupled anharmonic oscillators, one per site, with field and conjugate momentum operators $\hat\phi(n)$ and $\hat\pi(n)$ that satisfy $[\hat\phi(n),\hat\pi(n')]=i\delta_{nn'}$.
Its Hamiltonian is
\begin{equation}
\label{eq:H}
H=\sum_{n=0}^{L-1}\Bigl(\frac12\hat\pi^2(n)+\frac12 m_b^2\hat\phi^2(n)
-\frac{1}{2}\hat\phi(n)\bigl(\hat\phi(n-1)+\hat\phi(n+1)-2\hat\phi(n)\bigr)+\frac{g_b}{4!}\hat\phi^4(n)\Bigr)\,,
\end{equation}
with periodic boundary conditions $\hat\phi(n+L)=\hat\phi(n)$, where $m_b$ and $g_b$ denote the bare mass and the bare coupling.
Natural units are used and the spatial lattice spacing is set to unity.

All states are described in the field basis given by
\begin{equation}
\hat\phi(n)\ket{\phi}=\phi_n\ket{\phi}\,, \qquad \phi=(\phi_0,\dots,\phi_{L-1})\in\mathbb{R}^L\,, \qquad
\braket{\phi|\phi'}=\delta^L(\phi-\phi')\,, \qquad \int d\phi\,\ket{\phi}\bra{\phi}=\one\,,
\end{equation}
where $d\phi=\prod_n d\phi_n$.
A state $\ket\Psi$ is then represented by its wave function $\Psi(\phi)=\braket{\phi|\Psi}$, a function of the field configuration $\phi$, and it is this function that will be represented by a neural network.
The operator $\hat\pi(n)$ acts on wave functions as $-i\partial/\partial\phi_n$, so that the first term of \cref{eq:H} becomes $-\frac12\sum_n\partial^2/\partial\phi_n^2$, while all other terms are diagonal in the field basis.

The symmetries of the Hamiltonian provide two quantum numbers for its eigenstates, the lattice momentum and the field parity.
Let the translation operator $\hat T_m$, the reflection $\hat R$, and the field parity $\hat P_s$ be defined by their action on field configurations, and thus on states,
\begin{equation}
\label{eq:sym}
\begin{aligned}
\braket{\phi|\hat T_m|\Psi}&=\braket{\hat T_m\phi|\Psi}\,, & (\hat T_m\phi)_n&=\phi_{n+m}\,,\\
\braket{\phi|\hat R|\Psi}&=\braket{\hat R\phi|\Psi}\,, & (\hat R\phi)_n&=\phi_{-n}\,,\\
\braket{\phi|\hat P_s|\Psi}&=\braket{-\phi|\Psi}\,.
\end{aligned}
\end{equation}
Here and in the following, site indices are understood modulo $L$.
All three operators commute with $H$.
The eigenstates of $H$ can therefore be chosen to be eigenstates of $\hat T_1$ with eigenvalue $e^{iq}$, where $q=2\pi\ell/L$ is the lattice momentum and $\ell=-L/2+1,\dots,L/2$, and to be even or odd under $\hat P_s$.
Since $\hat R$ maps $q$ to $-q$, the levels with $0<|\ell|<L/2$ are twofold degenerate.
Furthermore, because $H$ is real in the field basis, the eigenfunctions of $H$ can also be chosen to be real.
For $0<|\ell|<L/2$ these real eigenfunctions combine $\pm q$ and are not eigenfunctions of $\hat T_1$.
In contrast, the eigenfunctions for $\ell=0$ and $\ell=L/2$ are non-degenerate and are real eigenfunctions of $\hat T_1$.
All eigenfunctions of $H$ can therefore be labeled by $|\ell|$.
In the following, the eigenvalues of $H$ are denoted by $E_1\le E_2\le\dots$, which means that for an $m$-fold degenerate level we have $E_k=E_{k+1}=\ldots=E_{k+m-1}$.
We denote the vacuum by $\ket\Omega$, and its energy by $E_\Omega=E_1$.

For $g_b=0$, the theory reduces to a set of independent normal modes with frequencies
\begin{equation}
\label{eq:omega}
\omega_\ell^2 = m_b^2 + 4\sin^2\frac{\pi\ell}{L}
\end{equation}
and vacuum energy $E_\Omega=\frac12\sum_\ell\omega_\ell$.
A state with definite occupation numbers $n_\ell\ge0$ has excitation energy $\sum_\ell n_\ell\omega_\ell$, total lattice momentum $2\pi\sum_\ell\ell n_\ell/L$ (mod $2\pi$), and field parity $(-1)^{\sum_\ell n_\ell}$.
The spectrum of the free theory thus provides an exact benchmark.
For $L=8$ and $m_b^2=1/18$, in particular, the lowest levels are those listed in \cref{tab:free}.

\begin{table}[tbp]
\centering
\begin{tabular}{@{}D{.}{.}{1.5}cccl@{}}
\toprule
\multicolumn{1}{c}{$E-E_\Omega$} & $|\ell|$ & $\hat P_s$ & deg. & content \\
\midrule
0 & $0$ & $+$ & $1$ & vacuum \\
0.23570 & $0$ & $-$ & $1$ & one particle at rest ($\omega_0$) \\
0.47140 & $0$ & $+$ & $1$ & two particles at rest \\
0.70711 & $0$ & $-$ & $1$ & three particles at rest \\
0.80084 & $1$ & $-$ & $2$ & one particle with $|\ell|=1$ ($\omega_1$) \\
0.94281 & $0$ & $+$ & $1$ & four particles at rest \\
\bottomrule
\end{tabular}
\caption{\label{tab:free}Lowest levels of the free theory for $L=8$ and $m_b^2=1/18$, with momentum index $|\ell|$ (lattice momentum $\pm2\pi|\ell|/L$), field parity, and degeneracy.}
\end{table}

To test the method in different physical regimes, three theories with $L=8$ are studied in this paper: a free theory, for which the spectrum is known exactly, a weakly interacting theory, and a strongly interacting, nonperturbative theory with negative bare mass squared (\cref{tab:params}).
In the interacting theories, the same labels as in the free theory are used for the levels with the corresponding quantum numbers.
To give an example, ``one particle at rest'' denotes the lowest $\hat P_s$-odd level with $\ell=0$.

\begin{table}[tbp]
\centering
\begin{tabular}{@{}lcD{.}{.}{1.1}@{}}
\toprule
theory & $m_b^2$ & \multicolumn{1}{c}{$g_b$} \\
\midrule
free & $1/18$ & 0 \\
weak & $1/18$ & 0.1 \\
strong & $-0.2$ & 0.9 \\
\bottomrule
\end{tabular}
\caption{\label{tab:params}Bare parameters of the three theories.}
\end{table}

%=====================================================================================================================
\section{\label{sec:ite}Imaginary-time evolution of a subspace}
Excited states are harder to obtain than the vacuum, and the purpose of this section is to show how they become accessible in an imaginary-time evolution.
A generic state evolved in imaginary time, $\ket\Psi\to e^{-H\tau}\ket\Psi$, is driven toward the vacuum, since its component along the eigenstate with energy $E_n$ is suppressed by the factor $e^{-E_n\tau}$.
Similarly, if $N$ generic linearly independent states are evolved together~\cite{Bauer:1957,Rutishauser:1970,Saad:2011,Davies:1980,Ceperley:1988,Michael:1985,Luscher:1990}, the subspace they span approaches the span of the $N$ lowest eigenstates.
The low-lying spectrum is then extracted from the evolved subspace, for which any basis can be used.

Variational states that depend on a finite number of parameters can in general follow the imaginary-time evolution only approximately.
In this section we derive the equation of motion for the parameters that follows the evolution of the subspace as closely as possible.
The derivation also yields a measure of how well the exact evolution of the subspace is followed (\cref{sec:eom}).
However, the equation of motion does not determine how the states move within the subspace, and therefore we penalize this motion to keep the basis well-conditioned (\cref{sec:basis}).
The derivation holds for any parametrization of the states.
The neural-network ansatz used in this work is described in \cref{sec:ansatz}.

\subsection{\label{sec:subspace}Exact evolution and freedom of basis}
We consider $N$ states $\ket{\Psi_a(\theta)}$, $a=1,\dots,N$, which depend on a real parameter vector $\theta$ of dimension $N_p$ that comprises the parameters of all states,\footnote{States with different indices $a$ may depend on $\theta$ in different ways, e.g., through different components of the vector. In this work, the $N_p$ parameters are divided into $N$ groups of equal size, one for each state (\cref{sec:wf}).} and let the dependence on the imaginary time $\tau$ be carried by $\theta(\tau)$, with the initial parameters $\theta_0=\theta(0)$.
The subspace spanned by the states is denoted by
\begin{equation}
\Sp(\theta)=\mathrm{span}\{\ket{\Psi_1(\theta)},\dots,\ket{\Psi_N(\theta)}\}\,.
\end{equation}
We denote the orthogonal projector onto $\Sp$ by $P_\Sp$.
The states are assumed to be linearly independent, which is equivalent to the Gram matrix
\begin{equation}
\label{eq:gram}
G_{ab}(\theta) = \braket{\Psi_a(\theta)\vert\Psi_b(\theta)}
\end{equation}
being invertible.
For an operator $O$, we denote by $O\Sp$ the set of states $O\ket\Psi$ with $\ket\Psi\in\Sp$.
The subspace $\Sp$ is referred to as invariant if $H\Sp\subseteq\Sp$.
Since $H$ is Hermitian, this is the case if and only if $\Sp$ is spanned by $N$ eigenstates of $H$.

Let us first make the assumption (which will be lifted in the next subsection) that the imaginary-time evolution can be followed exactly.  Then each state follows $d\ket{\Psi_a}/d\tau=-H\ket{\Psi_a}$, and the initial subspace $\Sp(\theta_0)$ evolves into $e^{-H\tau}\Sp(\theta_0)$.
Provided $\Sp(\theta_0)$ contains no nonzero vector that is orthogonal to the $N$ lowest eigenstates of $H$, $e^{-H\tau}\Sp(\theta_0)$ approaches the invariant subspace spanned by the $N$ lowest eigenstates.
For each $n\le N$, it contains a state whose deviation from an eigenstate with energy $E_n$ decreases as $e^{-(E_{N+1}-E_n)\tau}$, since the components along the eigenstates above $E_N$ are suppressed relative to this eigenstate by at least this factor.
The lowest states thus converge fastest, and the convergence of the subspace as a whole is governed by the smallest of these gaps, $E_{N+1}-E_N$.
$N$ must therefore be chosen such that it does not cut through a degenerate multiplet, i.e., we require $E_N<E_{N+1}$.

Since the physical content is the subspace and not its basis, an arbitrary time-dependent change of basis may be included in the evolution, so that the states are only required to satisfy
\begin{equation}
\label{eq:ite}
\frac{d}{d\tau} \ket{\Psi_a} = - H \ket{\Psi_a} + \sum_{b=1}^N \ket{\Psi_b}\,\Lambda_{ba}\,,
\end{equation}
where the $N\times N$ matrix $\Lambda$, which may depend on $\tau$, is not prescribed and will be determined variationally below.
We refer to $\Lambda$ as the basis-change matrix.
The solution of \cref{eq:ite} at the time $\tau$ is
\begin{equation}
\label{eq:ite_sol}
\sum_b e^{-H\tau} \ket{\Psi_b(\theta_0)}\, \mathcal{T}_{ba}(\tau)\,,
\end{equation}
where $\mathcal{T}(\tau)$ is the solution of
\begin{equation}
\dot{\mathcal{T}} = \mathcal{T}\Lambda\,, \qquad \mathcal{T}(0)=\one\,.
\end{equation}
It follows that these states span $e^{-H\tau}\Sp(\theta_0)$ for any $\Lambda$, i.e., the subspace evolves as it does for $\Lambda=0$, where each state is evolved in imaginary time by itself.
The matrix $\Lambda$ parametrizes the redundancy in the choice of basis: $\Lambda\propto\one$ changes the overall normalization, a diagonal $\Lambda$ changes the norms of the individual states, and the off-diagonal elements mix the states.
The basis is irrelevant for the subspace but not in practice.
For $\Lambda=0$, every state converges individually to the vacuum, so that the states become nearly linearly dependent and the condition number of $G$ grows as $e^{2(E_N-E_1)\tau}$.
With $\Lambda$ determined variationally below, the motion of the states within $\Sp$ does not enter the equation of motion, so that $H$ no longer drives them toward the vacuum, and only a drift remains, which is controlled in \cref{sec:basis}.

\subsection{\label{sec:var}Variational principle}
In general, a set of states with a finite number of parameters cannot follow an arbitrary change of the states, and \cref{eq:ite} therefore has no exact solution.
For a given $a$, the difference between the two sides of \cref{eq:ite} is a vector in the Hilbert space, which is referred to as the residual vector in the following.
We use McLachlan's variational principle~\cite{McLachlan:1964} to choose the parameter velocity $\dot\theta$ at every time such that a suitable combination of the residual vectors is minimized.

It is instructive to consider the case of a single state first.
For $N=1$, \cref{eq:ite} reads $d\ket\Psi/d\tau=-(H-\Lambda)\ket\Psi$ with a number $\Lambda$, and since the time dependence is carried by the parameters, i.e., $d\ket\Psi/d\tau=\sum_k\dot\theta_k\partial_{\theta_k}\ket\Psi$, the residual vector is $\ket{R}=\sum_k\dot\theta_k\partial_{\theta_k}\ket\Psi+(H-\Lambda)\ket\Psi$.
Its squared norm relative to the one of the state, $\braket{R|R}/\braket{\Psi|\Psi}$, is to be minimized with respect to $\Lambda$ and $\dot\theta$.
Since $\Lambda$ enters only through the term $\Lambda\ket\Psi$, the norm is minimal with respect to $\Lambda$ when the component of $\ket R$ along $\ket\Psi$ vanishes, i.e., for $\Lambda=\bra\Psi\bigl(\sum_k\dot\theta_k\partial_{\theta_k}+H\bigr)\ket\Psi/\braket{\Psi|\Psi}$.
This component corresponds to a change of the norm of the state and is physically irrelevant.
Inserting this value of $\Lambda$, one obtains a linear least-squares problem for $\dot\theta$,
\begin{equation}
\label{eq:ls1}
\min_{\dot\theta}\,\Bigl\|(\one-P_\Psi)\Bigl(\sum_k\dot\theta_k\,\partial_{\theta_k}\ket\Psi+H\ket\Psi\Bigr)\Bigr\|\,,
\end{equation}
where $P_\Psi$ denotes the projector onto $\ket\Psi$ and $\| \cdot \|$ denotes the norm in the Hilbert space.
The linear combination $\sum_k\dot\theta_k\partial_{\theta_k}\ket\Psi$ of the parameter derivatives of the state is therefore chosen such that its component orthogonal to $\ket\Psi$ is as close as possible to that of $-H\ket\Psi$.
This is the stochastic reconfiguration method~\cite{BeccaSorella:2017} that is also used for NQS~\cite{Carleo:2017}.

For $N$ states one proceeds in the same way, except that the minimization with respect to $\Lambda$, which is now a matrix, removes all components of the residual vectors within the subspace $\Sp$, instead of the component along $\ket\Psi$.
The residual vectors of the individual states are
\begin{equation}
\label{eq:Ra}
\ket{R_a} = \sum_k\dot\theta_k\,\partial_{\theta_k}\ket{\Psi_a} + H\ket{\Psi_a} - \sum_b \ket{\Psi_b}\Lambda_{ba}\,,
\end{equation}
i.e., the differences between the two sides of \cref{eq:ite}.
For a single state, the quantity to be minimized was $\braket{R|R}/\braket{\Psi|\Psi}$.
To generalize this to $N$ states, we first assume that we have an orthonormal basis of $\mathcal{S}$ consisting of states $\ket{\bar\Psi_a}$.
The quantity to be minimized is then $\mathcal{R}^2=\sum_a\braket{\bar R_a|\bar R_a}$, where $\ket{\bar R_a}$ is the residual vector of $\ket{\bar\Psi_a}$.
Our basis consisting of the states $\ket{\Psi_a}$ is related to the orthonormal basis by
\begin{align}
  \ket{\bar\Psi_a}=\sum_b\ket{\Psi_b}\bigl(G^{-1/2}\bigr)_{ba}\,,
\end{align}
where $G$ is the Hermitian positive-definite Gram matrix of \cref{eq:gram}, and $G^{-1/2}$ is the Hermitian positive-definite matrix whose square is $G^{-1}$.
Since the residual vectors are linear in the states, with $\Lambda$ transformed accordingly, they are related in the same way, $\ket{\bar R_a}=\sum_b\ket{R_b}(G^{-1/2})_{ba}$.
We thus find
\begin{align}
  \label{eq:rdef}
  \mathcal{R}^2 = \mathrm{Tr}\left[ G^{-1}  K \right] \qquad \text{with} \qquad
  K_{ab} = \braket{R_a \vert R_b}\,,
\end{align}
which is independent of the choice of basis.
At fixed $\theta$, the quantities $\dot\theta$ and $\Lambda$ are determined by minimizing $\mathcal{R}$.

\subsection{\label{sec:stoch}Stochastic estimate}
The inner products in \cref{eq:gram,eq:rdef} are integrals over all field configurations, which we estimate by Monte Carlo sampling.
To this end, the identity operator is replaced by a stochastic estimate,
\begin{align}
\label{eq:stochproj}
   \int d\phi \ket{\phi}\bra{\phi} \to \frac1{N_s}\sum_{j=1}^{N_s} \frac{\ket{\phi^{(j)}}\bra{\phi^{(j)}}}{p(\phi^{(j)})}\,,
\end{align}
where the $N_s$ samples $\phi^{(j)}$, collected in $\Phi=(\phi^{(1)},\dots,\phi^{(N_s)})$, are field configurations drawn from a probability density $p(\phi)$.
The density must be nonzero wherever any of the $\Psi_a$ is nonzero.
A natural choice is
\begin{equation}
    p(\phi;\theta) = \frac1N \sum_{a=1}^N \vert\bar\Psi_a(\phi;\theta)\vert^2 = \frac1N \sum_{a,b=1}^N \Psi_a^*(\phi;\theta)\,\bigl(G(\theta)^{-1}\bigr)_{ab}\,\Psi_b(\phi;\theta)\,. \label{eq:pmix}
\end{equation}
We refer to the probability density $|\braket{\phi|\Psi}|^2/\braket{\Psi|\Psi}$ of the field configurations as the Born density of the state $\ket\Psi$.
The density of \cref{eq:pmix} is the average of the Born densities of the states of the orthonormal basis of $\Sp$ consisting of the states $\ket{\bar\Psi_a}$.
It does not depend on which orthonormal basis is chosen and is thus a property of the subspace.
Being a sum of non-negative terms, it vanishes only at configurations where all states of $\Sp$ vanish simultaneously, whereas the Born density of a single state vanishes at every node of that state.
This is important, because the estimates below contain averages of $|\partial_{\theta_k}\Psi_a(\phi;\theta)|^2/p(\phi;\theta)$, whose variance would diverge if $p$ were to vanish at a node of $\Psi_a$~\cite{Sinibaldi:2023,Wan:2026blur,Gao:2026}.
The matrix $G$ in \cref{eq:pmix} is itself known only through a Monte Carlo estimate.
Since a new set of samples is drawn at every step of the evolution (\cref{sec:algo}), we use in \cref{eq:pmix} the estimate of $G$ obtained from the samples of the preceding step.
The samples are generated with a hybrid Monte Carlo algorithm~\cite{Duane:1987} for the action $-\log p(\phi;\theta)$, which is run as $N_s$ independent Markov chains in parallel so that the current configurations of the chains are the $N_s$ samples (\cref{app:impl}).

All quantities of interest can now be expressed through three kinds of matrices that contain the wave functions, the action of $H$ on them, and their parameter derivatives on the samples.
These are the matrices $\Pm$ and $\E$ of dimension $N_s\times N$ and, for each state, the matrix $\M^{(a)}$ of dimension $N_s\times N_p$.
Their elements are given by
\begin{align}
\label{eq:PME}
    \Pm_{ja}(\Phi;\theta) &= \frac{\Psi_a(\phi^{(j)}; \theta)}{\sqrt{ N_s\, p(\phi^{(j)};\theta)}}, &
    \E_{ja}(\Phi;\theta) &= \frac{\braket{\phi^{(j)}|H|\Psi_a(\theta)}}{\sqrt{ N_s\, p(\phi^{(j)};\theta)}}, &
    \M^{(a)}_{jk}(\Phi;\theta) &= \frac{\partial_{\theta_k} \Psi_a(\phi^{(j)}; \theta)}{\sqrt{ N_s\, p(\phi^{(j)};\theta)}}\,.
\end{align}
The elements of $\E$ require the Laplacian $\sum_n\partial^2\Psi_a/\partial\phi_n^2$ of the wave functions, which we compute exactly by automatic differentiation.
With the estimate of \cref{eq:stochproj}, every inner product between the states, their parameter derivatives, and $H\ket{\Psi_a}$ becomes a product of these matrices.
For example, $\braket{\Psi_a|H|\Psi_b}\to(\Pm^\dagger\E)_{ab}$.
The Gram matrix is given by $G=\Pm^\dagger\Pm$, and the quantity $\mathcal{R}$ of \cref{eq:rdef} by
\begin{align}\label{eq:r2}
\mathcal{R}^2 = \left\Vert \left(A - \Pm\Lambda\right)G^{-1/2} \right\Vert_F^2\,,
\qquad A_{ja} = \bigl(\M^{(a)}\dot\theta\bigr)_j + \E_{ja}\,,
\end{align}
where $\Vert\cdot\Vert_F$ is the Frobenius norm and $A$ is a matrix of dimension $N_s\times N$.
The $a$-th column of $A$ contains the values of $\sum_k\dot\theta_k\,\partial_{\theta_k}\Psi_a+H\Psi_a$ on the samples, weighted as in \cref{eq:PME}, and thus represents the state $(d/d\tau+H)\ket{\Psi_a}$, which vanishes if $\ket{\Psi_a}$ follows the imaginary-time evolution exactly.
Likewise, the $a$-th column of $\Pm\Lambda$ represents the state $\sum_b\ket{\Psi_b}\Lambda_{ba}$ in $\Sp$, so that $A-\Pm\Lambda$ represents the residual vectors of \cref{eq:Ra}.
Since $\Lambda$ is free, its optimal choice removes from each column of $A$ the component within $\Sp$ (\cref{sec:eom}), and only the component orthogonal to $\Sp$ contributes to $\mathcal{R}$.
This is the intended behavior, since a component within $\Sp$, whether it comes from the velocity of the states or from $H\ket{\Psi_a}$, changes only the basis and not the subspace (\cref{sec:subspace}).

\subsection{\label{sec:eom}Equation of motion}
The minimization of $\mathcal{R}$ is now a problem of linear algebra, which is solved in two steps, first for $\Lambda$ and then for $\dot\theta$.
At fixed $\dot\theta$, the minimization with respect to $\Lambda$ is a linear least-squares problem with solution
\begin{equation}
\label{eq:Lambda}
\Lambda = G^{-1}\Pm^\dagger A\,.
\end{equation}
Inserting it into \cref{eq:r2}, one obtains
\begin{align}\label{eq:r2proj}
\min_\Lambda \mathcal{R}^2 = \left\Vert Q A\, G^{-1/2} \right\Vert_F^2\,,
\qquad Q = \one - \Pm G^{-1}\Pm^\dagger\,,
\end{align}
where $Q$ is the orthogonal projector onto the complement of the column space of $\Pm$, i.e., the stochastic version of $\one-P_\Sp$.
Each column of $A$ can be decomposed into a linear combination of the columns of $\Pm$, which represents a state in $\Sp$, and a remainder orthogonal to all columns of $\Pm$.
Since $Q\Pm=0$, the projector removes the first part, so that the components of the columns of $A$ within $\Sp$ do not contribute to $\min_\Lambda\mathcal{R}^2$.

Since $A$ is linear in $\dot\theta$, \cref{eq:r2proj} is a quadratic function of $\dot\theta$.
It assumes the standard form of a least-squares problem if the $N$ columns of $QAG^{-1/2}$ are stacked into a single vector of dimension $NN_s$.
The stacking defines a matrix $\tilde\M$ of dimension $NN_s\times N_p$ and a vector $\tilde\E$ of dimension $NN_s$, which consist of the $N$ blocks
\begin{align}
\label{eq:stack}
\tilde\M_b &= \sum_a (G^{-1/2})_{ab}\, Q\M^{(a)}, &
\tilde\E_b &= \sum_a (G^{-1/2})_{ab}\, Q\E_{: a}\,, \qquad b=1,\dots,N\,,
\end{align}
where $\E_{: a}$ is the $a$-th column of $\E$.
In terms of these,
\begin{equation}
\label{eq:r2final}
\min_\Lambda \mathcal{R}^2 = |\tilde\M\dot\theta + \tilde\E|^2\,,
\end{equation}
and the minimum is attained at the solution of
\begin{equation}
\label{eq:eom}
    (\tilde\M^\dagger \tilde\M)\dot{\theta} = - \tilde\M^\dagger \tilde\E\,.
\end{equation}
This is the equation of motion of the parameters, which we integrate with the Euler method with step size $\delta\tau$.

In practice only the products
\begin{align}
\label{eq:MtMt}
\tilde\M^\dagger\tilde\M &= \sum_{a,b} (G^{-1})_{ba}\, \bigl(Q\M^{(a)}\bigr)^\dagger Q\M^{(b)}, &
\tilde\M^\dagger\tilde\E &= \sum_{a,b} (G^{-1})_{ba}\, \bigl(Q\M^{(a)}\bigr)^\dagger Q\E_{: b}
\end{align}
are required, and the square root of $G$ never needs to be computed.

The matrix $\tilde\M^\dagger\tilde\M$, which for $N=1$ is known as the quantum geometric tensor in the NQS literature, may be singular and in general is ill-conditioned~\cite{Park:2020yug}.
In \cref{eq:eom} it is therefore replaced by $\tilde\M^\dagger \tilde\M + \epsilon \one$ with a small regulator $\epsilon>0$, which is equivalent to adding $\epsilon|\dot\theta|^2$ to the right-hand side of \cref{eq:r2final} before the minimization.

The residual
\begin{equation}\label{eq:residual}
    r = |\tilde\M\dot\theta + \tilde\E|
\end{equation}
indicates how well the ansatz is able to follow the exact evolution.
The normalized quantity
\begin{align}
\label{eq:rhat}
    \hat r=\frac{r}{|\tilde\E|}
\end{align}
is referred to as the relative residual of the evolution of the subspace.
The normalization $|\tilde\E|$ is the value of $\min_\Lambda\mathcal{R}$ for $\dot\theta=0$, i.e., for states that do not move.
Since $r$ is the minimum with respect to $\dot\theta$, it cannot exceed this value, and the relative residual lies between 0 and 1.
This holds for exact expectation values, by which we mean in the following that the Monte Carlo estimates are replaced by the exact integrals over the field configurations.
A value $\hat r=0$ means that the ansatz follows the exact imaginary-time evolution of $\Sp$, and $\hat r=1$ that the tangent space of the ansatz, i.e., the space spanned by the parameter derivatives of the states, contains no direction that reduces the residual.

\subsection{\label{sec:basis}Control of the basis}
The residual constrains only the motion of the states out of $\Sp$, since their motion within $\Sp$ is removed by the projector $Q$.
How the states move within $\Sp$ is therefore not determined by the minimization of the residual, since $\Lambda$ adapts to any such motion (\cref{eq:Lambda}).
It is left to the regulator $\epsilon$, which selects the solution $\dot\theta$ of minimal norm in parameter space, and not the one for which the states move least in Hilbert space.
As a consequence, the states can drift toward linear dependence.
Since the sampling density, the equation of motion, and the energies do not depend on the basis, such a drift is harmless in principle, but in practice it leads to an ill-conditioned matrix $G$, i.e., to a large ratio of its largest to its smallest eigenvalue, and thus limits the accuracy to which $G^{-1}$ and the projector $Q$ can be computed.
A basis for which this ratio remains moderate is referred to as well-conditioned.
The basis can be kept well-conditioned in several ways.
In linear subspace iteration, it is orthonormalized explicitly after every step~\cite{Rutishauser:1970,Saad:2011}.
For NQS, the overlaps of the states can be penalized in the objective function~\cite{Pathak:2021,Entwistle:2023}, or the states can be combined into a determinant, which prevents them from collapsing onto one another~\cite{Pfau:2024,Hendry:2025}.
Here we instead penalize the motion of the states within $\Sp$ directly, since this motion is the freedom that the equation of motion leaves open.
Specifically, we add a basis penalty, i.e., a penalty for motion of the states within $\Sp$, to the regulator,
\begin{equation}
\label{eq:gaugepen}
\epsilon|\dot\theta|^2 \;\to\; \epsilon|\dot\theta|^2+\zeta\,\dot\theta^\dagger B\,\dot\theta\,,
\qquad B=\sum_{a,b}(G^{-1})_{ba}\bigl(P_\parallel\M^{(a)}\bigr)^\dagger P_\parallel\M^{(b)}\,,
\end{equation}
where $\zeta>0$ and $P_\parallel=\one-Q$ projects onto $\Sp$.
Since $\M^{(a)}\dot\theta$ represents the velocity $d\ket{\Psi_a}/d\tau$ on the samples, the penalty $\dot\theta^\dagger B\,\dot\theta$ is the squared norm of the components of the velocities that lie within $\Sp$, with the same basis-independent weight $G^{-1}$ as in the residual.

The residual depends only on the components of the velocities perpendicular to $\Sp$, and the penalty only on those within $\Sp$.
However, both are generated by the same parameters, so a change of $\theta$ that produces the required perpendicular motion will in general also move the states within $\Sp$.
With the penalty, $\dot\theta$ no longer minimizes the residual alone, and the residual at the solution is therefore larger than without the penalty.
The value of $\zeta$ is a compromise between a well-conditioned basis and a small residual.
With $\zeta=10^{-3}$, the value used in this work, the condition number of $G$ stays below $3\times10^5$ in all runs (\cref{fig:conv}), which is unproblematic in double precision.
The condition number is dominated by the different norms of the basis states.
For the normalized states it is between 34 and 233.

\subsection{\label{sec:algo}Summary of the algorithm}
The complete imaginary-time evolution is summarized in \cref{alg:ite}.
\begin{center}
\fbox{\begin{minipage}{0.96\textwidth}
\refstepcounter{algorithm}\label{alg:ite}%
\textbf{Algorithm \thealgorithm.} Imaginary-time evolution of the subspace spanned by $N$ neural quantum states.\par\vspace{2pt}\hrule\vspace{4pt}
\begin{algorithmic}[1]
\Require parametrized wave functions $\Psi_a(\phi;\theta)$, $a=1,\dots,N$; $N_s$ Markov chains; step size $\delta\tau$; regulator $\epsilon$; basis penalty $\zeta$; $G=\one$
\For{$\tau=\delta\tau,2\delta\tau,\dots$ up to the final time}
\State advance the chains to draw $N_s$ samples $\phi^{(j)}$ from $p$ of \cref{eq:pmix}, with $G$ of the previous step \Comment{\cref{eq:pmix}}
\State evaluate $\Psi_a(\phi^{(j)};\theta)$, $\partial_{\theta_k}\Psi_a(\phi^{(j)};\theta)$, and $\braket{\phi^{(j)}|H|\Psi_a(\theta)}$; form $\Pm$, $\E$, $\M^{(a)}$ \Comment{\cref{eq:PME}}
\State compute $G=\Pm^\dagger\Pm$; apply $Q=\one-\Pm G^{-1}\Pm^\dagger$ to $\M^{(a)}$ and $\E$; form $\tilde\M^\dagger\tilde\M$, $\tilde\M^\dagger\tilde\E$, $B$ \Comment{\cref{eq:MtMt}}
\State solve $(\tilde\M^\dagger\tilde\M+\epsilon\one+\zeta B)\,\dot\theta=-\tilde\M^\dagger\tilde\E$ for $\dot\theta$ \Comment{\cref{eq:eom}}
\State update $\theta\gets\theta+\delta\tau\,\dot\theta$
\EndFor
\State on new, independent sets of samples, determine the energies and their uncertainties \Comment{\cref{sec:energies}}
\end{algorithmic}
\end{minipage}}
\end{center}

%=====================================================================================================================
\section{\label{sec:energies}Energies and error bounds}
The evolution described in the previous section provides a subspace, but not yet the energies.
Extracting them requires the diagonalization of a matrix, and readers familiar with the generalized eigenvalue problem of lattice QCD will recognize the procedure.
The less standard part of this section concerns the uncertainties of the energies.
The diagonalization yields only upper bounds on the exact eigenvalues.
To bound the errors of the energies, lower bounds are needed as well, and these can be obtained from the energy variance of the states.

\subsection{\label{sec:gevp}Diagonalization in the subspace}
At any $\tau$, the best approximation to the eigenstates of $H$ within $\Sp$ is obtained by diagonalizing $H$ restricted to $\Sp$, which is known as the Rayleigh--Ritz method.
In a non-orthogonal basis, the diagonalization takes the form of the generalized eigenvalue problem (GEVP)
\begin{equation}
\label{eq:gevp}
\Hm\, v_n = \lambda_n\, G\, v_n\,, \qquad \Hm_{ab} = \braket{\Psi_a|H|\Psi_b}\,, \qquad v_n^\dagger G v_m = \delta_{nm}\,.
\end{equation}
The vectors $v_n$, the states $\ket{\tilde\Psi_n}=\sum_a (v_{n})_a\ket{\Psi_a}$, and the energies $\lambda_1\le\dots\le \lambda_N$ obtained in this way are referred to as Ritz vectors, Ritz states, and Ritz energies.
The latter are estimates of the exact energies $E_1,\dots,E_N$.
They are upper bounds, $\lambda_n\ge E_n$, a statement that generalizes the familiar variational bound on the vacuum energy to the excited levels and is known as the Hylleraas--Undheim--MacDonald theorem~\cite{Hylleraas:1930,MacDonald:1933}.
Since the GEVP is invariant under a change of basis of $\Sp$, neither $\Lambda$ nor any other choice of basis affects $\lambda_n$ and $\ket{\tilde\Psi_n}$.

The stochastic estimate of the matrix $\Hm$ is $\Pm^\dagger\E$, which is Hermitian only up to stochastic noise.
We do not symmetrize it but use the eigenvalues and right eigenvectors of $G^{-1}\Pm^\dagger\E$ (the non-symmetric estimator), for a reason that is given in \cref{sec:invariant} below.

\subsection{\label{sec:gevpqcd}Relation to the GEVP of lattice QCD}
If the evolution were exact, the states at the time $\tau$ would be given by \cref{eq:ite_sol}.
The matrices in \cref{eq:gevp} would then be
\begin{equation}
G(\tau) = \mathcal{T}(\tau)^\dagger C(2\tau)\, \mathcal{T}(\tau)\,, \qquad \Hm(\tau) = -\mathcal{T}(\tau)^\dagger \dot C(2\tau)\, \mathcal{T}(\tau)\,,
\end{equation}
with the correlation matrix
\begin{equation}
C_{ab}(t)=\braket{\Psi_a(\theta_0)|e^{-Ht}|\Psi_b(\theta_0)}\,.
\end{equation}
Setting $z_n=\mathcal{T}(\tau)v_n$, \cref{eq:gevp} is thus equivalent to
\begin{equation}
\label{eq:gevpqcd}
-\dot C(2\tau)\,z_n = \lambda_n\,C(2\tau)\,z_n\,.
\end{equation}
In lattice QCD, the low-lying spectrum is extracted from a matrix of Euclidean correlation functions by solving the GEVP
\begin{equation}
\label{eq:gevplat}
C(t)\,z_n=\mu_n(t,t_0)\,C(t_0)\,z_n
\end{equation}
with a reference time $t_0<t$~\cite{Michael:1985,Luscher:1990,Blossier:2009}, and \cref{eq:gevpqcd} is the derivative form of this equation.
The initial NQS subspace $\Sp(\theta_0)$ thus plays the role of the basis of interpolating operators, and the evolution time $\tau$ that of half the Euclidean time separation.
This correspondence is not accidental, since the GEVP of lattice QCD is itself a Rayleigh--Ritz problem, in the basis $e^{-Ht/2}O_i\ket{\Omega}$ of interpolating operators $O_i$, which is the origin of its name as the variational method~\cite{Michael:1985,Luscher:1990}. A related method using a basis spanned by interpolating operators applied to an NQS vacuum is presented in~\cite{Park:2026}.

This shows again that the corrections from higher states decrease exponentially with $\tau$, as they do in lattice QCD with $t=2\tau$.
There is, however, an important difference.
In lattice QCD the evolution is exact, and the signal-to-noise ratio deteriorates with $t$.
Here the samples are drawn from the evolved states themselves, so that the statistical errors do not grow with $\tau$, but the evolution of $\Sp$ is only approximate.

\subsection{\label{sec:cv}Measurement on independent samples}
The Ritz energies obtained directly from the GEVP are biased~\cite{Blunt:2018}, because the Ritz vectors are determined from the same samples on which the energies are then evaluated.
Since the Ritz vectors minimize the energies estimated on these samples, they partly select directions in which the estimates are biased low, so that the upper bounds of the energies come out too low unless $\Sp$ is an invariant subspace of $H$, for which this bias vanishes.
In the following, energies evaluated on the samples from which the Ritz vectors were determined are referred to as in-sample, and energies evaluated on independent samples as out-of-sample.
The same terms are used for other estimates, such as the residual.

The bias is avoided by separating the determination of the Ritz vectors from the measurement of their energies.
The Ritz vectors $v_n$ are determined once, from the GEVP with $G$ and $\Hm$ estimated on a large set of samples, which fixes the Ritz states.
Their energies and energy variances are then measured on samples from independent Markov chains,
\begin{equation}
\label{eq:cv}
\lambda_n = \frac{v_n^\dagger\Pm'^\dagger\E' v_n}{v_n^\dagger\Pm'^\dagger\Pm' v_n}\,, \qquad
\sigma_n^2 = \frac{|(\E'-\lambda_n\Pm')v_n|^2}{v_n^\dagger\Pm'^\dagger\Pm' v_n}\,,
\end{equation}
where the primes denote the matrices of \cref{eq:PME} evaluated on these independent samples.
Since the states are fixed, these expressions are ordinary estimates of the expectation value $\braket{\tilde\Psi_n|H|\tilde\Psi_n}$ and of the energy variance $\sigma_n^2=\braket{\tilde\Psi_n|(H-\lambda_n)^2|\tilde\Psi_n}$ of the normalized states $\ket{\tilde\Psi_n}$ and carry no fitting bias.
All energies quoted in this paper are obtained in this way, and from now on $\lambda_n$ and $\sigma_n$ denote these out-of-sample values.

The quantity $\sigma_n$ is referred to as the energy spread of the Ritz state in the following.
It should not be confused with a statistical error: the energy spread is a property of the state, does not decrease with the number of samples, and vanishes only for an exact eigenstate.

Fixing the vectors on a finite set of samples has one side effect.
For $n>1$ the vectors $v_n$ are not exact Ritz vectors of the projected Hamiltonian, and the bound $\lambda_n\ge E_n$ is then not guaranteed, since an admixture of lower Ritz states decreases $\lambda_n$ at second order.
The effect turns out to be negligible (\cref{sec:results}).

\subsection{\label{sec:invariant}Invariant subspaces and the relative residual}
Both the non-symmetric estimator of \cref{sec:gevp} and the equation of motion, \cref{eq:eom}, have the remarkable property that they are exact for any set of samples if $\Sp$ is an invariant subspace.
If $\Sp$ is invariant, $H\ket{\Psi_a}=\sum_b\ket{\Psi_b}\bar H_{ba}$ with an $N\times N$ matrix $\bar H$, and thus $\braket{\phi|H|\Psi_a}=\sum_b\braket{\phi|\Psi_b}\bar H_{ba}$ for every configuration, which implies $\E=\Pm \bar H$ for every set of samples.
It follows, first, that $G^{-1}\Pm^\dagger\E=\bar H$ exactly, so that the Ritz energies have no statistical error.
This is the strong zero-variance principle of the non-symmetric estimator~\cite{Nightingale:2001}.
Second, since $Q\Pm=0$, one obtains $\tilde\E=0$, $\dot\theta=0$ (also with the regulator and the basis penalty), $r=0$, and $\Lambda=\bar H$.
An invariant subspace is therefore a fixed point of the equation of motion, exactly and for every finite set of samples, independently of the parametrization and of the sampling density.
The full matrix $\Lambda$ is essential for this property.
With a diagonal $\Lambda$, i.e., with only one energy shift per state, the equation of motion would change the states even if their span is invariant, unless each of them is an eigenstate.

If $\Sp$ is not invariant, $|\tilde\E|$ is nonzero and measures how far $\Sp$ is from being invariant.
More precisely, if $\Hm=\Pm^\dagger\E$ is Hermitian, a short calculation using $G^{-1}=\sum_n v_n v_n^\dagger$ shows that
\begin{equation}
\label{eq:var_sum}
|\tilde\E|^2 = \sum_{n=1}^N |(\E-\lambda_n\Pm)v_n|^2\,,
\end{equation}
where each term is the stochastic estimate of the energy variance $\braket{\tilde\Psi_n|(H-\lambda_n)^2|\tilde\Psi_n}$ of a Ritz state.
The square of the normalization of the relative residual of \cref{eq:rhat} is thus the sum of the energy variances of the Ritz states of $\Sp$, and $\hat r^2$ is the fraction of this sum that the ansatz cannot remove.
Close to convergence, where $|\tilde\E|^2$ is the small remaining variance, a value $\hat r\approx1$ then means that the evolution makes no further progress, not that the states are of low quality.

This interpretation of the relative residual holds in exact expectation values.
With a finite number of samples, the relative residual is affected by the same fitting bias as the Ritz energies: on the samples on which $\dot\theta$ is determined it is biased low.
The interpretation given above applies instead to the relative residual of the same $\dot\theta$ evaluated on an independent set of samples, which we refer to as the out-of-sample relative residual.
The latter is not bounded by 1.
The part of $\dot\theta$ that fits the statistical fluctuations of the samples on which it is determined increases the residual on independent samples, and values above 1 are in fact not uncommon when this part dominates.
All conclusions drawn from the relative residual in this paper are based on its out-of-sample value.

\subsection{\label{sec:bounds}Error bounds}
Two classical bounds are available that only require the energy spread $\sigma_n$ of \cref{eq:cv}.

The first is the Weinstein bound~\cite{Weinstein:1934}, which states that the interval $[\lambda_n-\sigma_n, \lambda_n+\sigma_n]$ contains at least one eigenvalue of $H$.
While it needs no information beyond $\lambda_n$ and $\sigma_n$, it has two shortcomings.
It does not specify which eigenvalue lies in the interval, so that overlapping intervals for different $n$ may refer to the same eigenvalue.
Moreover, its half-width $\sigma_n$ is linear in the error of the state, while the error of the energy is quadratic.

The second bound avoids both shortcomings at the price of an additional input.
Let $E$ be an eigenvalue of $H$ and $\beta$ a number such that no eigenvalue lies in the open interval $(E,\beta)$, i.e., $\beta$ is a lower bound for the next larger eigenvalue.
For every eigenvalue $x$ of $H$ one then has $(x-E)(x-\beta)\ge0$, and hence $\braket{(H-E)(H-\beta)}\ge0$ in any normalized state.
For a state with expectation value $\lambda<\beta$ and variance $\sigma^2$ this inequality reads $\sigma^2+(\lambda-E)(\lambda-\beta)\ge0$, or
\begin{equation}
\label{eq:temple}
E \;\ge\; \lambda-\frac{\sigma^2}{\beta-\lambda}\,.
\end{equation}
For the ground state this is Temple's lower bound~\cite{Temple:1928}, and the general case is known as the Kato--Temple bound~\cite{Kato:1949}.
Together with the variational upper bound of \cref{sec:gevp}, it implies
\begin{equation}
\label{eq:kt}
\lambda_n-\Delta_n \le E_n \le \lambda_n\,, \qquad \Delta_n=\frac{\sigma_n^2}{\beta_n-\lambda_n}\,,
\end{equation}
for the Ritz states, where $\beta_n$ is a lower bound for the smallest eigenvalue of $H$ above $E_n$.
We refer to $\Delta_n$ as the Kato--Temple width.
For a degenerate multiplet, \cref{eq:kt} applies to each of its Ritz states with $\beta_n$ above the whole multiplet, and for excitation energies it gives
\begin{equation}
\label{eq:ktdiff}
\lambda_n-\lambda_1-\Delta_n\le E_n-E_1\le \lambda_n-\lambda_1+\Delta_1\,.
\end{equation}
The Kato--Temple width is quadratic in the error of the state, like the error of the energy itself: $\Delta_n=\sigma_n\cdot\sigma_n/(\beta_n-\lambda_n)$ is smaller than the half-width $\sigma_n$ of the Weinstein interval by the factor $\sigma_n/(\beta_n-\lambda_n)$.
It refers to a definite eigenvalue $E_n$.
For these two reasons we use the Kato--Temple width as the systematic uncertainty of our energies.

The additional input is the lower bound $\beta_n$ on the next eigenvalue.
We obtain it from the Weinstein interval of the next Ritz state, $\beta_n=\lambda_{n'}-\sigma_{n'}$, where $n'$ is the first Ritz state above the multiplet of $n$.
In doing so we assume that the Ritz states identify the lowest levels correctly, i.e., that the Weinstein interval of the state $n'$ contains the eigenvalue $E_{n'}$ and that no eigenvalue lies between $E_n$ and $E_{n'}$.
These assumptions are sufficient for $\beta_n$ to be a lower bound on the next eigenvalue above $E_n$.
The Kato--Temple width is a bound only under these assumptions, which cannot be proven within the NQS computation and has to be scrutinized in every application.
Here we do so by means of the quantum numbers of the Ritz states and by a comparison with the levels of the EPI computation in each symmetry sector (\cref{sec:results}).

Since $\beta_n$ is obtained from the next Ritz state, the state $n'$ that belongs to the highest multiplet of interest must be part of the evolved subspace as well, and for the first assumption to hold it must have converged well enough for its Weinstein interval to contain $E_{n'}$.
However, the highest states of an evolved subspace are the ones that converge most slowly, since their rate of convergence is set by their distance to the first level outside the subspace (\cref{sec:subspace}).
We therefore evolve, besides the levels of interest, the next level and the complete multiplet above it.
The latter is included only because it speeds up the convergence of the level below, and no use is made of its energies.

%=====================================================================================================================
\section{\label{sec:ansatz}Neural-network ansatz}
The requirements on the parametrization of the wave functions $\Psi_a$ are few.
The wave functions must be normalizable, they should be able to represent states in all momentum sectors, and they must be able to change sign, since the wave functions of all states other than the vacuum have nodes.
The ansatz described in this section satisfies these requirements.
In addition, it is constructed such that it contains the wave functions of the vacuum and of the one-particle states of the free theory exactly.
All parameters are nevertheless learned, in the free theory as in the interacting ones.

\subsection{\label{sec:wf}Wave function}
All $N$ wave functions have the same functional form $\chi$ and differ only in their parameters, $\Psi_a(\phi;\theta)=\chi(\phi;\theta^{(a)})$.
Here $\theta^{(a)}$ is a real vector of $n_p$ parameters that belongs to the state $a$ alone, and the parameter vector of \cref{sec:ite} is composed of these $N$ groups, $\theta=(\theta^{(1)},\dots,\theta^{(N)})$, so that $N_p=Nn_p$.
Since the eigenfunctions of $H$ can be chosen to be real, a real ansatz is sufficient for the computation of the spectrum, and we set
\begin{equation}
\label{eq:ansatz}
\chi(\phi;\theta^{(a)}) = \exp\Bigl(\mathrm{NN}^{(m)}(\phi;\theta^{(a)}) - \tfrac12|K(\theta^{(a)})\phi|^2\Bigr)\,S(\phi;\theta^{(a)})\,,
\qquad S(\phi;\theta^{(a)}) = \mathrm{NN}^{(s)}(\phi;\theta^{(a)}) + u(\theta^{(a)})\cdot\phi\,.
\end{equation}
Here $\mathrm{NN}^{(m)}$ and $\mathrm{NN}^{(s)}$ are two neural networks whose outputs are bounded by construction (\cref{sec:arch}), $u\in\mathbb{R}^L$ is a vector, and $K$ is a matrix that is specified below.
The parameter vector $\theta^{(a)}$ consists of disjoint groups of components: the parameters of $\mathrm{NN}^{(m)}$, those of $\mathrm{NN}^{(s)}$, the components of $u$, and the coefficients of $K$.
Each part of \cref{eq:ansatz} depends only on its own group; $u(\theta^{(a)})$, for example, is a subvector of $\theta^{(a)}$.
The first factor in \cref{eq:ansatz} is positive and provides a Gaussian envelope~\cite{Rovira:2025} with a correction from the network $\mathrm{NN}^{(m)}$.
The second factor $S$ is real and can change sign, so that it alone determines the nodes of the wave function, while it contributes to the magnitude as well.
A related separation, into networks for the magnitude and for the sign or phase, is used in Refs.~\cite{Torlai:2018,Szabo:2020}.

The envelope is constructed such that every momentum mode has its own Gaussian width.
To this end, $K$ is taken to be a translation-invariant convolution, $(K\phi)_n=\sum_{d=-\rho}^{\rho}k_{|d|}\phi_{n+d}$, with a symmetric kernel of range $\rho$ whose coefficients $k=(k_0,\dots,k_\rho)$ are components of $\theta^{(a)}$.
The quadratic form $\tfrac12\phi^TK^TK\phi$ is then diagonal in momentum space, with eigenvalues $|\hat k(q;k)|^2$, where $\hat k(q;k)=\sum_{d=-\rho}^{\rho} k_{|d|}e^{iqd}$, and it is positive definite as long as $\hat k(q;k)\neq0$ for all momenta.
Since the outputs of $\mathrm{NN}^{(m)}$ and $\mathrm{NN}^{(s)}$ are bounded by construction and $S$ grows at most linearly in $\phi$, the quadratic form dominates for $|\phi|\to\infty$ and the wave function is then normalizable.
In the imaginary-time evolutions of this work, $\hat k(q)$ stays away from zero: at the end of the evolution, $\hat k(q)^2\ge0.19$ for all states and momenta.

An envelope of this form contains the exact wave function of the vacuum state of the free theory.
The latter is given by $\exp(-\tfrac12\phi^T\hat\omega\phi)$, where $\hat\omega$ is the positive square root of the matrix of the quadratic part of the potential and has the eigenvalues $\omega_\ell$ of \cref{eq:omega}, which range from $\omega_0=0.24$ to $\omega_4=2.0$.
With constant $\mathrm{NN}^{(m)}$ and $S$, the ansatz reproduces it if $|\hat k(q)|^2=\omega_\ell$, a condition that can be satisfied exactly for $\rho=L/2$.
However, the free solution is not imposed.
The coefficients $k_d$ are learned in all three theories, starting from the same width of order one for all modes (\cref{app:impl}).

The linear term $u\cdot\phi$ of the second factor $S$ is included so that the single-particle states of the free theory can be represented exactly, by $S=u\cdot\phi$ with $u_n\propto\cos(2\pi\ell n/L)$ or $\sin(2\pi\ell n/L)$ and parameters of order one.
The multi-particle states require a nonlinear $S$, which the network $\mathrm{NN}^{(s)}$ has to provide.

\subsection{\label{sec:arch}Network architecture}
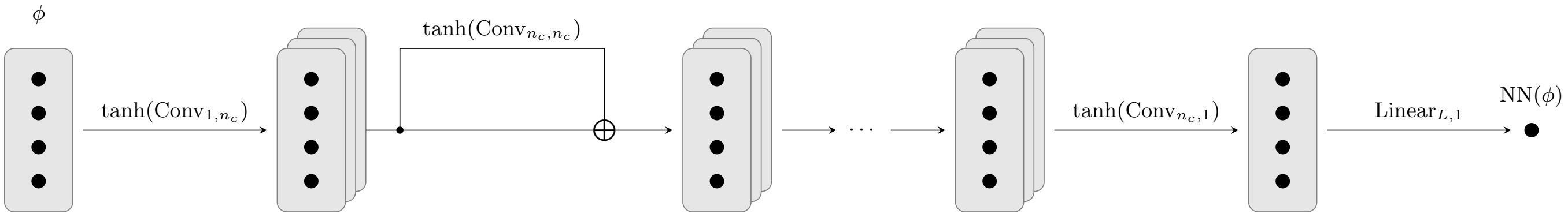
\begin{figure}[tbp]
\centering
\resizebox{\textwidth}{!}{%
\begin{tikzpicture}[>=stealth]
    \tikzset{
      stack/.pic={
        \foreach \dx/\dy in {0.3/0.3, 0.15/0.15, 0/0}{
          \begin{scope}[shift={(\dx,\dy)}]
            \draw[rounded corners, fill=gray!20, draw=gray]
                  (-0.5,-1.2) rectangle (0.5,1.2);
            \fill (0,0.75) circle (3pt);
            \fill (0,0.25) circle (3pt);
            \fill (0,-0.25) circle (3pt);
            \fill (0,-0.75) circle (3pt);
          \end{scope}
        }
      },
      config/.pic={
        \draw[rounded corners, fill=gray!20, draw=gray] (-0.5,-1.2) rectangle (0.5,1.2);
            \fill (0,0.75) circle (3pt);
            \fill (0,0.25) circle (3pt);
            \fill (0,-0.25) circle (3pt);
            \fill (0,-0.75) circle (3pt);
      }
    }
    \pic at (0,0) {config};
    \node at (0,1.7) {$\phi$};
    \draw[->] (0.65,0) -- (3.35,0) node[midway, above] {$\tanh(\mathrm{Conv}_{1,n_c})$};
    \pic at (4.0,0) {stack};
    \node (add) at (8.3,0) {$\bigoplus$};
    \draw (4.8,0) -- (add.center);
    \fill (5.3,0) circle (1.5pt);
    \draw (5.3,0) -- (5.3,1.2) -- (8.3,1.2)
          node[midway, above] {$\tanh(\mathrm{Conv}_{n_c,n_c})$} -- (add.center);
    \draw[->] (add.center) -- (9.3,0);
    \pic at (9.95,0) {stack};
    \draw[->] (10.9,0) -- (11.7,0);
    \node at (12.1,0) {$\cdots$};
    \draw[->] (12.5,0) -- (13.3,0);
    \pic at (13.95,0) {stack};
    \draw[->] (14.9,0) -- (17.6,0) node[midway, above] {$\tanh(\mathrm{Conv}_{n_c,1})$};
    \pic at (18.25,0) {config};
    \draw[->] (18.9,0) -- (21.6,0) node[midway, above] {$\mathrm{Linear}_{L,1}$};
    \fill (21.9,0) circle (3pt);
    \node at (21.9,0.5) {$\mathrm{NN}(\phi)$};
\end{tikzpicture}}
\caption{\label{fig:model}Architecture of the networks $\mathrm{NN}^{(m)}$ and $\mathrm{NN}^{(s)}$ of \cref{eq:ansatz,eq:nn}, drawn for $n_c=3$ channels (stacked panels) and $L=4$ sites (dots). In our numerical work we use $n_c=4$ and $L=8$. The skip-connection layers are indicated by $\bigoplus$, and the dots stand for the remaining skip-connection layers ($n_d-2$ in total). All convolutions use kernel size 3 and periodic padding.}
\end{figure}

The two networks have the same architecture, a stack of convolutional layers followed by a linear layer (\cref{fig:model}).
Let $\mathrm{Conv}_{c,c'}$ be a one-dimensional convolution from $c$ to $c'$ channels with kernel size 3, periodic padding, and a bias term, and $\mathrm{Linear}_{L,1}$ an affine map from $\mathbb{R}^L$ to $\mathbb{R}$.
The network is then defined by
\begin{align}
x^{(1)} &= \tanh\bigl(\mathrm{Conv}_{1,n_c}(\phi)\bigr)\,, \nonumber\\
x^{(l+1)} &= x^{(l)}+\tanh\bigl(\mathrm{Conv}_{n_c,n_c}(x^{(l)})\bigr)\,, \qquad l=1,\dots,n_d-2\,, \nonumber\\
\mathrm{NN}(\phi) &= \mathrm{Linear}_{L,1}\Bigl(\tanh\bigl(\mathrm{Conv}_{n_c,1}(x^{(n_d-1)})\bigr)\Bigr)=\sum_{n}w_n\tanh\bigl(\mathrm{Conv}_{n_c,1}(x^{(n_d-1)})\bigr)_n+b\,,
\label{eq:nn}
\end{align}
i.e., it consists of $n_d$ convolutional layers and a final linear layer.
The first convolutional layer maps the field to $n_c$ channels, the following $n_d-2$ are skip-connection (ResNet) layers~\cite{He:2016} with $n_c$ channels, and the last maps the $n_c$ channels to a single one, whose $L$ values are combined by the linear layer with the weights $w_n$ and the bias $b$.
The convolutions are equivariant under translations~\cite{Fukushima:1980bvc,Cohen:2016}.
With a translation-invariant readout, such as a sum over the sites, the output of the network would therefore be invariant under translations and could only contribute to states with zero momentum.
The final linear layer has site-dependent weights $w_n$ instead, so that the network can represent states in all momentum sectors.
Since the hyperbolic tangent in front of the final layer takes values between $-1$ and $1$, the output of the network is bounded, $|\mathrm{NN}(\phi)|\le\sum_n|w_n|+|b|$.
The bias $b$ is present only in $\mathrm{NN}^{(s)}$, since a constant in $\mathrm{NN}^{(m)}$ would be an overall factor of the wave function, which is already carried by $S$.

In this work $n_d=8$, $n_c=4$, and $\rho=L/2$, in which case the ansatz of \cref{eq:ansatz} has $n_p=712$ real parameters for $L=8$, namely those of the two networks, $u$, and $k_0,\dots,k_\rho$.
The $N$ wave functions $\Psi_a$ are of this form, each with its own two networks and its own parameters, and thus $N_p=712N$.
The parameters are initialized such that the second factor $S$ of the initial wave functions fluctuates around 1 (\cref{app:impl}).

To summarize, the only property of the theory that enters the ansatz is its free limit: the envelope and the linear term are chosen such that the ansatz contains the wave functions of the vacuum and of the one-particle states of the free theory exactly.
Nothing specific to the interacting theories enters.
In the free theory, the results for the vacuum and the one-particle states are therefore a test of the algorithm alone, since the ansatz contains these wave functions exactly, whereas the results for the multi-particle states also test the expressivity of the networks.

%=====================================================================================================================
\section{\label{sec:spectrum}Low-lying spectrum}
The purpose of this section is to establish whether the method reproduces known energies within the uncertainties it assigns to them.
In the free theory the exact spectrum is available for this test.
For the interacting theories, independent reference values must first be obtained, and we do so with a dedicated EPI computation.
As will be seen, the NQS energies agree with the reference values within the uncertainties assigned to them.

\subsection{\label{sec:epi}Reference values from the Euclidean path integral}
The EPI computation uses the same Hamiltonian of \cref{eq:H}, and its main elements are summarized in the following.
Euclidean time is discretized with spacing $a_t$ (in units of the spatial lattice spacing) by a symmetric Trotter splitting, which leads to the action
\begin{equation}
\label{eq:epi}
S_E=\sum_{s}\Bigl(\sum_{n}\frac{(\phi_{s+1,n}-\phi_{s,n})^2}{2a_t}+a_t\,V(\phi_s)\Bigr)
\end{equation}
and to energies $E(a_t)=E+O(a_t^2)$.
Here, $V$ denotes the terms of \cref{eq:H} other than the first one.
We use a periodic lattice with $L=8$ sites in space and extent $64$ in time, i.e., we have $64/a_t$ time slices, which we label by $s$ so that Euclidean time is $t=sa_t$.
The correlation functions are computed with a two-level algorithm~\cite{Luscher:2001up}.

In each symmetry sector, labeled by the momentum index $|\ell|$ and the field parity, the correlation matrix of a small basis of operators is computed and the GEVP of \cref{eq:gevplat} is solved~\cite{Michael:1985,Luscher:1990,Blossier:2009}.
The same rule is applied to all levels: the reference time is $t_0=1$, and the resulting effective energies are averaged over the window $t_0+0.5\le t\le2t_0$, in which the condition $t_0\ge t/2$ of Ref.~\cite{Blossier:2009} is satisfied.
The computation is repeated at the temporal lattice spacings $a_t=1/2$, $1/3$, $1/4$, and $1/6$, and the temporal continuum limit ($a_t\to0$) is taken by a least-squares fit $E(a_t)=E+c\,a_t^2$ through all of them, in which each value is weighted with its inverse squared statistical error.
Two systematic uncertainties are estimated and added in quadrature.
The first covers the contamination by excited states and is obtained by repeating the analysis with $t_0=1.5$ and $t_0=2$, while the second covers the continuum limit and is given by the difference to a fit without the coarsest spacing.

The results are listed in \cref{tab:epi}.
Besides the levels that are compared with the NQS results below, the table includes the second $\hat P_s$-odd level at $\ell=0$ and the lowest level with $|\ell|=2$, which serve as cross-checks of the procedure in the free theory and of the level ordering assumed in \cref{sec:results}.
In the free theory, all five levels agree with the exact values within their total uncertainties.
In all comparisons below, the EPI error is the statistical and systematic error combined in quadrature.

\begin{table}[tbp]
\centering
\adjustbox{max width=\textwidth}{\begin{tabular}{@{}lcccD{.}{.}{1.13}D{.}{.}{1.5}D{.}{.}{1.3}D{.}{.}{1.5}D{.}{.}{3.5}@{}}
\toprule
theory & $|\ell|$ & $\hat P_s$ & $k$ & \multicolumn{1}{c}{$E-E_\Omega$} & \multicolumn{1}{c}{exact} & \multicolumn{1}{c}{$\chi^2/\mathrm{dof}$} & \multicolumn{1}{c}{analysis} & \multicolumn{1}{c}{continuum} \\
\midrule
free & 0 & $-$ & 1 & 0.23555(25)(46) & 0.23570 & 0.4/2 & 0.00045 & 0.00012 \\
 & 0 & $+$ & 1 & 0.4699(10)(23) & 0.47140 & 1.2/2 & 0.0019 & 0.0014 \\
 & 0 & $-$ & 2 & 0.7000(34)(80) & 0.70711 & 1.5/2 & 0.0063 & 0.0050 \\
 & 1 & $-$ & 1 & 0.8012(05)(12) & 0.80084 & 0.7/2 & 0.0012 & 0.0003 \\
 & 2 & $-$ & 1 & 1.433(01)(15) & 1.43372 & 1.8/2 & 0.015 & 0.001 \\
\midrule
weak & 0 & $-$ & 1 & 0.28754(37)(44) & \multicolumn{1}{c}{--} & 3.6/2 & 0.00009 & 0.00043 \\
 & 0 & $+$ & 1 & 0.5918(14)(24) & \multicolumn{1}{c}{--} & 1.4/2 & 0.0005 & 0.0024 \\
 & 0 & $-$ & 2 & 0.909(05)(12) & \multicolumn{1}{c}{--} & 1.1/2 & 0.011 & 0.005 \\
 & 1 & $-$ & 1 & 0.81825(67)(68) & \multicolumn{1}{c}{--} & 0.3/2 & 0.00047 & 0.00050 \\
 & 2 & $-$ & 1 & 1.442(01)(17) & \multicolumn{1}{c}{--} & 2.3/2 & 0.017 & 0.002 \\
\midrule
strong & 0 & $-$ & 1 & 0.21409(29)(54) & \multicolumn{1}{c}{--} & 1.9/2 & 0.00038 & 0.00038 \\
 & 0 & $+$ & 1 & 0.5487(10)(72) & \multicolumn{1}{c}{--} & 4.3/2 & 0.0064 & 0.0034 \\
 & 0 & $-$ & 2 & 0.940(03)(14) & \multicolumn{1}{c}{--} & 2.3/2 & 0.013 & 0.006 \\
 & 1 & $-$ & 1 & 0.7982(07)(25) & \multicolumn{1}{c}{--} & 5.1/2 & 0.0004 & 0.0024 \\
 & 2 & $-$ & 1 & 1.434(01)(17) & \multicolumn{1}{c}{--} & 0.1/2 & 0.017 & <0.001 \\
\bottomrule
\end{tabular}
}
\caption{\label{tab:epi}EPI excitation energies $E-E_\Omega$ in the temporal continuum limit ($a_t\to0$) with statistical and systematic errors, from the temporal lattice spacings $a_t=1/2$, $1/3$, $1/4$, and $1/6$, with $\chi^2/\mathrm{dof}$ of the fit $E+c\,a_t^2$ and the two contributions to the systematic error (analysis, i.e., averaging window, $t_0$, and excited states; continuum limit, see text). The levels are labeled by the momentum index $|\ell|$, the field parity $\hat P_s$, and the index $k$ that counts the excited levels of the sector in the order of increasing energy. In the free theory these are, in the order of the table, the states with one, two, and three particles at rest and the one-particle states with $|\ell|=1$ and $|\ell|=2$ (\cref{tab:free}). For the free theory, the exact values follow from \cref{eq:omega}.}
\end{table}

\subsection{\label{sec:setup}Setup of the NQS computation}
The algorithm of \cref{sec:algo} is applied to the three theories of \cref{tab:params}, with $N$ wave functions of the form of \cref{eq:ansatz}.
The number of states $N$ is chosen as follows.
The levels of interest are the lowest six in the free theory and the lowest five in the weak and the strong theory, the smallest sets that include the $|\ell|=1$ doublet completely (in the interacting theories, the doublet lies below the state with three particles at rest).
To these we add the next level, which provides the lower bound $\beta_n$ for the Kato--Temple width of the doublet (\cref{sec:bounds}), and the doublet above it, which speeds up the convergence of the next level, and thus choose $N=9$ in the free theory and $N=8$ in the weak and the strong theory.

Each run starts from the initialization described in \cref{app:impl} and uses $N_s=1000$ chains, i.e., samples per step (\cref{sec:stoch}), a step size $\delta\tau=0.02$ up to $\tau=60$, the regulator $\epsilon=10^{-4}$, and the basis penalty $\zeta=10^{-3}$.
Four runs with different seeds, labeled 0--3, are performed for each theory.

After the evolution, the Ritz vectors are determined once, and the energies of the corresponding Ritz states are measured according to \cref{eq:cv} on samples from independent Markov chains, with statistical errors obtained from the spread over these samples (\cref{app:impl}).

\subsection{\label{sec:results}Results}
\begin{figure}[tbp]
\centering
\includegraphics[width=\textwidth]{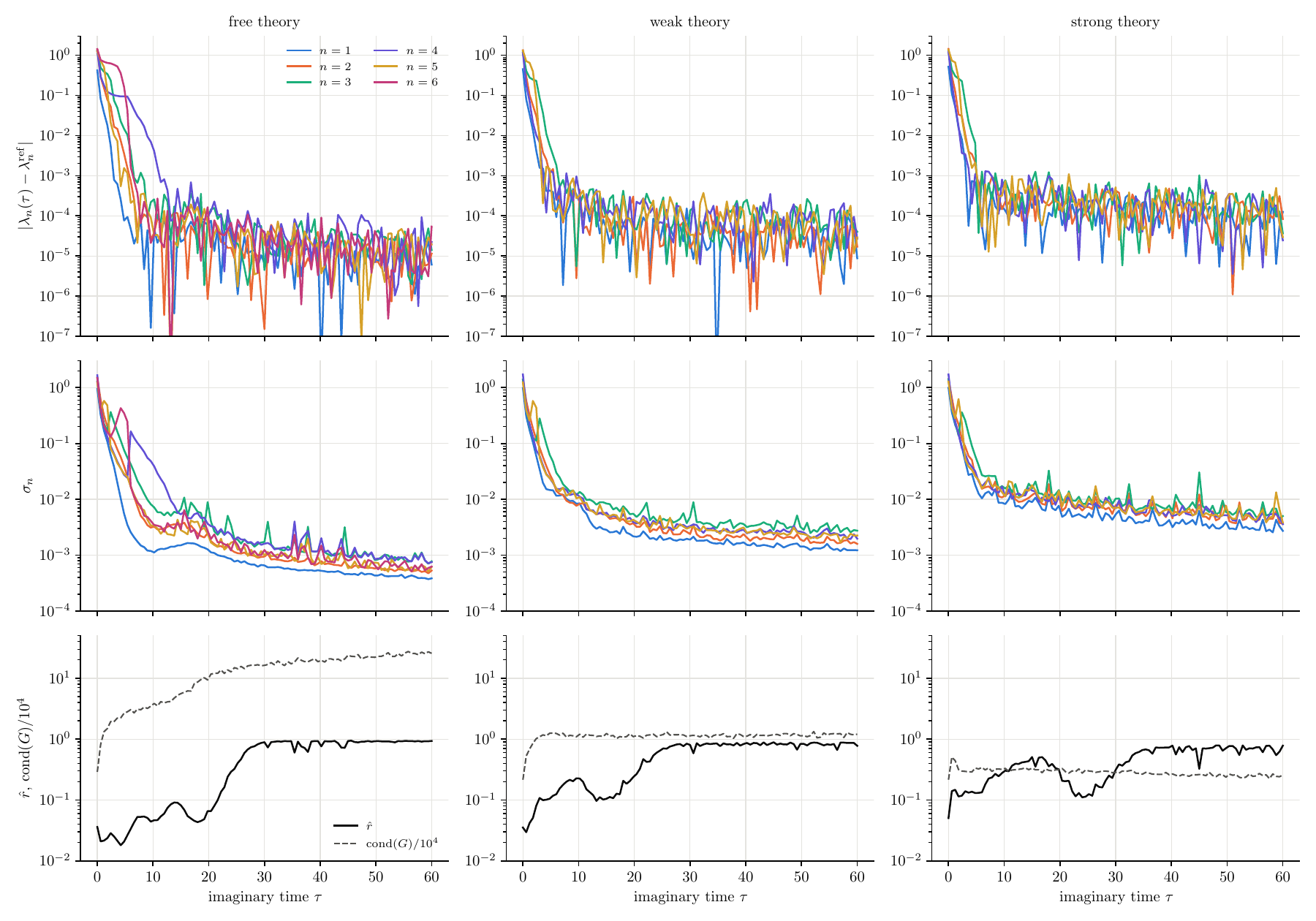}
\caption{\label{fig:conv}Convergence of the imaginary-time evolution for run 0 of each theory. Top: deviation of the in-sample Ritz energies $\lambda_n(\tau)$ from $\lambda_n^{\rm ref}$, i.e., from the exact levels (free theory) or the final out-of-sample values (interacting theories). Middle: in-sample energy spreads $\sigma_n$. Bottom: in-sample relative residual $\hat r$ and $\mathrm{cond}(G)/10^4$. All quantities are estimated during the evolution on $N_s=1000$ samples.}
\end{figure}

The evolution of run 0 of each theory is shown in \cref{fig:conv}.
In all three theories the energies of the levels of interest converge well before the end of the evolution, the higher levels later than the lower ones, as is familiar from the GEVP in lattice QCD.

The levels are identified by the quantum numbers of the Ritz states, which are determined from the expectation values of $\hat T_1$ and $\hat P_s$ measured together with the energies.
All Ritz states turn out to have the quantum numbers expected from \cref{tab:free}, namely $\langle\hat P_s\rangle\approx\pm1$, $\langle\hat T_1\rangle\approx1$ for the states at rest, and $\langle\hat T_1\rangle\approx\cos(\pi/4)$ for the states of a doublet, the latter being the expectation value of $\hat T_1$ in a real eigenfunction that combines $\pm q$ with $q=2\pi/L$ (\cref{sec:phi4}).
This is true also for the three additional states.
The lowest of them has the quantum numbers of the level that follows the doublet, so that it is the state $n'$ from which the lower bound $\beta_n$ for the doublet is obtained (\cref{sec:bounds}).
The other two form a complete doublet in all three theories, so that the evolved subspace does not cut through a multiplet.

\begin{figure}[tbp]
\centering
\includegraphics[width=\textwidth]{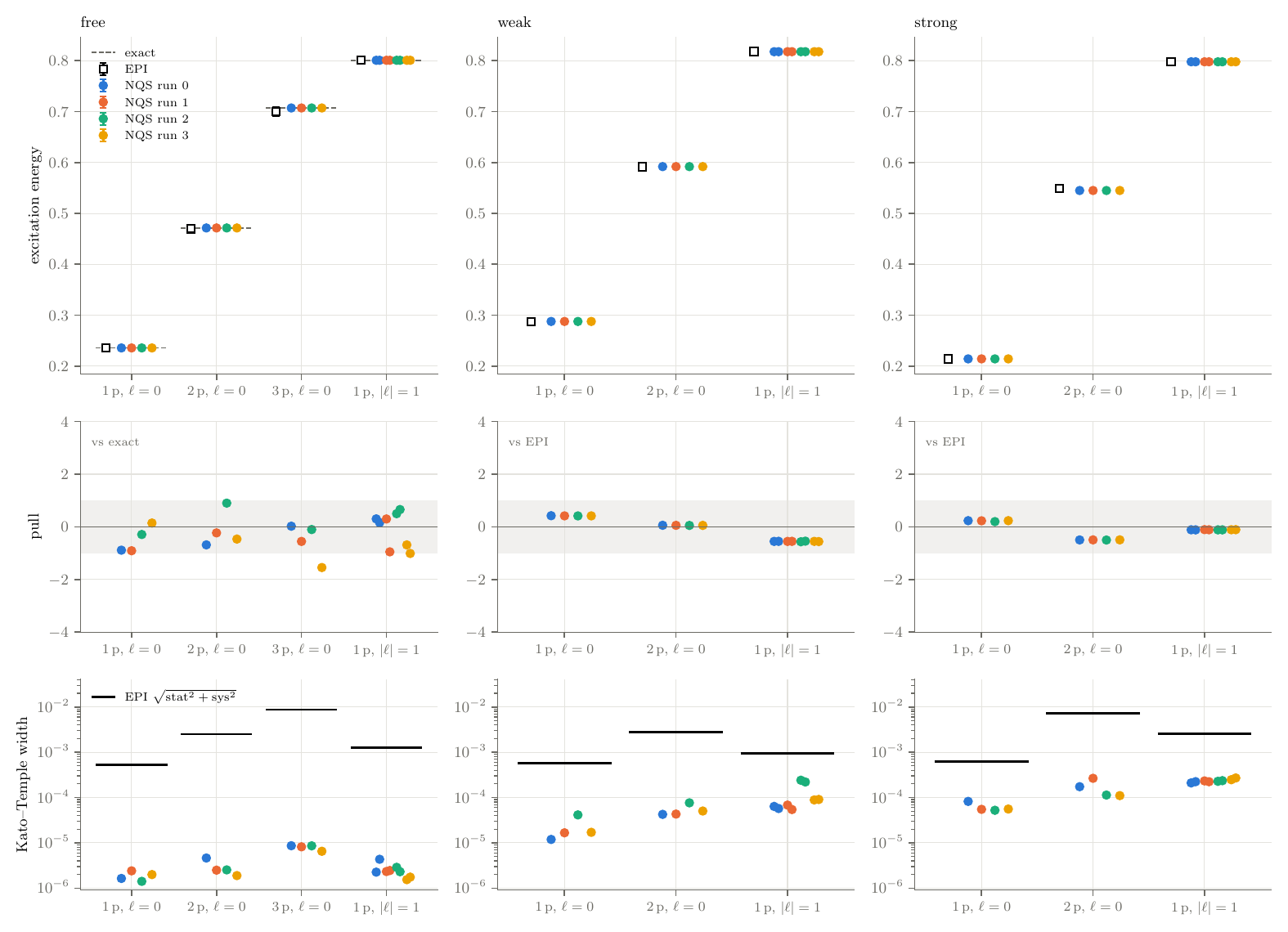}
\caption{\label{fig:results}Top: excitation energies of the individual runs (circles), showing how strongly the spectrum changes between the three theories. The deviations from the reference values are not visible on this scale and are shown in the rows below. The NQS values are compared to the EPI computation (open squares). For the free theory, they are also compared to the exact values (dashed). In the free theory, the EPI values serve as a test of the EPI procedure. The levels are labeled as in \cref{tab:results}, and the two Ritz states of the doublet are shown next to each other. The error bars (which are smaller than the symbols) are the Kato--Temple widths combined in quadrature with the statistical errors. Middle: pulls with respect to the exact values (free theory) and the EPI values (weak and strong theories) as in \cref{tab:results}; the band indicates $\pm1$. Bottom: Kato--Temple widths of $E_n-E_1$ (the larger of $\Delta_1$ and $\Delta_n$, \cref{eq:ktdiff}), compared to the total EPI uncertainty $\sqrt{\mathrm{stat}^2+\mathrm{sys}^2}$ (horizontal bars).}
\end{figure}

The vacuum energies are listed in \cref{tab:e1}.
The excitation energies of run 0 are listed in \cref{tab:results}, those of all four runs in \cref{tab:resultsall} of \cref{app:ite}, and all of them are shown in \cref{fig:results}.
Each value comes with a statistical error and with the Kato--Temple width as systematic uncertainty (\cref{tab:kt}).
The excitation energies are compared with the exact values in the free theory and with the EPI values of \cref{sec:epi} in the interacting theories.
The agreement is quantified by the pull, i.e., the deviation from the reference value divided by the statistical error, the Kato--Temple width on the side of the deviation, and the uncertainty of the reference value, added in quadrature.

In the free theory, the excitation energies agree with the exact values to a few parts in a million.
The Kato--Temple widths are two to three orders of magnitude smaller than the energy spreads of the states (\cref{tab:kt}), which shows what is gained from a bound that is quadratic in the error of the state.
At this level of precision the widths are comparable to the statistical errors, and the intervals then cover the exact values as often as is expected for statistical errors (18 of 20 intervals).

In the interacting theories, all excitation energies are compatible with the EPI values, with pulls of at most $0.6$ in magnitude.
The uncertainties of the NQS values are smaller than those of the EPI values by factors between 4 and 66 (bottom row of \cref{fig:results}).
This comparison is meant to show that the errors of the NQS computation are controlled and competitive, and not that NQS are fundamentally more precise than the EPI in this application.

The precision reached in this way appears to be limited by the regulator $\epsilon$ of the equation of motion.
The relative residual shown in \cref{fig:conv} is the in-sample value, since this is the one that is obtained at every step of the evolution without additional samples.
It is biased low (\cref{sec:invariant}) and stays below 1.
Measured on independent samples at the end of the evolution, the out-of-sample relative residual of \cref{eq:rhat} is equal to 1 within a few percent in all runs, so that no further progress is made with $\epsilon=10^{-4}$.
If the regulator is lowered by three or more orders of magnitude, however, the out-of-sample relative residual of the resulting $\dot\theta$ drops well below 1, to between $0.25$ and $0.6$ at $\epsilon=10^{-8}$.
The tangent space thus still contains directions that reduce the residual but are suppressed by the regulator, since $\tilde\M^\dagger\tilde\M$ has small eigenvalues in these directions.
Whether a continuation with a smaller regulator by itself improves the energies further remains to be tested.

\begin{table}[tbp]
\centering
\begin{tabular}{@{}llD{.}{.}{1.15}@{}}
\toprule
theory & run & \multicolumn{1}{c}{$\lambda_1$} \\
\midrule
free & 0 & 5.22206306(75)^{+0}_{-68} \\
free & 1 & 5.2220631(8)^{+0}_{-11} \\
free & 2 & 5.22206232(54)^{+0}_{-53} \\
free & 3 & 5.22206300(68)^{+0}_{-91} \\
weak & 0 & 5.2552526(21)^{+0}_{-61} \\
weak & 1 & 5.2552553(25)^{+0}_{-82} \\
weak & 2 & 5.255254(3)^{+0}_{-27} \\
weak & 3 & 5.255254(2)^{+0}_{-10} \\
strong & 0 & 4.919754(5)^{+0}_{-48} \\
strong & 1 & 4.919744(5)^{+0}_{-52} \\
strong & 2 & 4.919758(5)^{+0}_{-52} \\
strong & 3 & 4.919748(5)^{+0}_{-45} \\
\bottomrule
\end{tabular}

\caption{\label{tab:e1}Vacuum energies $\lambda_1$ of the individual runs, with statistical error and Kato--Temple width (\cref{eq:kt}) in units of the last digit, $\lambda_1(\mathrm{stat})^{+0}_{-\Delta_1}$. The upper entry is zero, since $\lambda_1$ is a variational upper bound on the exact vacuum energy, which thus lies between $\lambda_1-\Delta_1$ and $\lambda_1$ up to the statistical error. The exact value for the free theory is $E_\Omega=5.22206244$.}
\end{table}

\begin{table}[tbp]
\centering
\begin{tabular}{@{}lccccD{.}{.}{1.14}D{.}{.}{1.13}D{.}{.}{2.2}@{}}
\toprule
theory & $|\ell|$ & $\hat P_s$ & $k$ & $n$ & \multicolumn{1}{c}{$\lambda_n-\lambda_1$} & \multicolumn{1}{c}{reference} & \multicolumn{1}{c}{pull} \\
\midrule
free & 0 & $-$ & 1 & 2 & 0.2357011(11)^{+7}_{-12} & 0.2357023 & -0.89 \\
 & 0 & $+$ & 1 & 3 & 0.4714033(17)^{+7}_{-43} & 0.4714045 & -0.69 \\
 & 0 & $-$ & 2 & 4 & 0.7071070(20)^{+7}_{-84} & 0.7071068 & +0.02 \\
 & 1 & $-$ & 1 & 5 & 0.8008390(12)^{+7}_{-19} & 0.8008383 & +0.30 \\
 &  &  &  & 6 & 0.8008390(15)^{+7}_{-41} &  & +0.16 \\
\midrule
weak & 0 & $-$ & 1 & 2 & 0.287778(4)^{+6}_{-11} & 0.28754(37)(44) & +0.42 \\
 & 0 & $+$ & 1 & 3 & 0.591944(6)^{+6}_{-42} & 0.5918(14)(24) & +0.06 \\
 & 1 & $-$ & 1 & 4 & 0.817722(5)^{+6}_{-64} & 0.81825(67)(68) & -0.55 \\
 &  &  &  & 5 & 0.817724(4)^{+6}_{-57} &  & -0.55 \\
\midrule
strong & 0 & $-$ & 1 & 2 & 0.214232(8)^{+48}_{-82} & 0.21409(29)(54) & +0.23 \\
 & 0 & $+$ & 1 & 3 & 0.54501(1)^{+5}_{-17} & 0.5487(10)(72) & -0.50 \\
 & 1 & $-$ & 1 & 4 & 0.79787(1)^{+5}_{-21} & 0.7982(07)(25) & -0.11 \\
 &  &  &  & 5 & 0.79787(1)^{+5}_{-22} &  & -0.12 \\
\bottomrule
\end{tabular}

\caption{\label{tab:results}Excitation energies $\lambda_n-\lambda_1$ of the Ritz states $n$ of run 0, with statistical error and Kato--Temple widths $^{+\Delta_1}_{-\Delta_n}$ (\cref{eq:ktdiff}) in units of the last digit, compared to the exact values (free theory) and to the EPI values of \cref{tab:epi} (weak and strong theories). The levels are labeled as in \cref{tab:epi}; the level with $|\ell|=1$ is a doublet with two Ritz states. The pull is defined in the text. The results of all four runs are listed in \cref{tab:resultsall}.}
\end{table}

\begin{table}[tbp]
\centering
\begin{tabular}{@{}lccD{.}{.}{1.7}D{.}{.}{1.3}D{.}{.}{1.7}@{}}
\toprule
theory & $n$ & level & \multicolumn{1}{c}{$\sigma_n$} & \multicolumn{1}{c}{$\beta_n-\lambda_n$} & \multicolumn{1}{c}{$\Delta_n$} \\
\midrule
free & 1 & vacuum & 4.0\times10^{-4} & 0.235 & 6.8\times10^{-7} \\
 & 2 & $1\,\mathrm{p},\,\ell=0$ & 5.3\times10^{-4} & 0.235 & 1.2\times10^{-6} \\
 & 3 & $2\,\mathrm{p},\,\ell=0$ & 1.0\times10^{-3} & 0.235 & 4.3\times10^{-6} \\
 & 4 & $3\,\mathrm{p},\,\ell=0$ & 8.9\times10^{-4} & 0.093 & 8.4\times10^{-6} \\
 & 5 & $1\,\mathrm{p},\,|\ell|=1$ & 5.2\times10^{-4} & 0.141 & 1.9\times10^{-6} \\
 & 6 & $1\,\mathrm{p},\,|\ell|=1$ & 7.6\times10^{-4} & 0.141 & 4.1\times10^{-6} \\
 & 7 & next level, $\lambda_{n'}-\lambda_1=0.943$ & 1.3\times10^{-3} & \multicolumn{1}{c}{--} & \multicolumn{1}{c}{--} \\
\midrule
weak & 1 & vacuum & 1.3\times10^{-3} & 0.286 & 6.1\times10^{-6} \\
 & 2 & $1\,\mathrm{p},\,\ell=0$ & 1.8\times10^{-3} & 0.301 & 1.1\times10^{-5} \\
 & 3 & $2\,\mathrm{p},\,\ell=0$ & 3.1\times10^{-3} & 0.223 & 4.2\times10^{-5} \\
 & 4 & $1\,\mathrm{p},\,|\ell|=1$ & 2.4\times10^{-3} & 0.088 & 6.4\times10^{-5} \\
 & 5 & $1\,\mathrm{p},\,|\ell|=1$ & 2.2\times10^{-3} & 0.088 & 5.7\times10^{-5} \\
 & 6 & next level, $\lambda_{n'}-\lambda_1=0.910$ & 5.0\times10^{-3} & \multicolumn{1}{c}{--} & \multicolumn{1}{c}{--} \\
\midrule
strong & 1 & vacuum & 3.2\times10^{-3} & 0.209 & 4.8\times10^{-5} \\
 & 2 & $1\,\mathrm{p},\,\ell=0$ & 5.2\times10^{-3} & 0.324 & 8.2\times10^{-5} \\
 & 3 & $2\,\mathrm{p},\,\ell=0$ & 6.6\times10^{-3} & 0.248 & 1.7\times10^{-4} \\
 & 4 & $1\,\mathrm{p},\,|\ell|=1$ & 5.1\times10^{-3} & 0.126 & 2.1\times10^{-4} \\
 & 5 & $1\,\mathrm{p},\,|\ell|=1$ & 5.3\times10^{-3} & 0.126 & 2.2\times10^{-4} \\
 & 6 & next level, $\lambda_{n'}-\lambda_1=0.932$ & 8.4\times10^{-3} & \multicolumn{1}{c}{--} & \multicolumn{1}{c}{--} \\
\bottomrule
\end{tabular}

\caption{\label{tab:kt}Ingredients of the Kato--Temple widths of \cref{eq:kt} for run 0 of each theory: energy spreads $\sigma_n$, gaps $\beta_n-\lambda_n$ to the lower bound on the next eigenvalue, and widths $\Delta_n$. The last row of each theory is the first Ritz state above the levels of interest, which provides $\beta_n$ for the highest multiplet.}
\end{table}

%=====================================================================================================================

\section{\label{sec:rte}Real-time evolution}
As a first application beyond the spectrum, a superposition of the two lowest eigenstates is evolved in real time.
We restrict this study to the free and the strong theory, the two extreme cases among the three theories of \cref{sec:spectrum}.
The initial state is chosen to be so simple that its exact evolution is known, since each of the two components only acquires a phase.
In the free theory, the eigenstates and energies are known analytically, and in the strong theory they are replaced by the Ritz states and energies of \cref{sec:spectrum}, up to whose errors the evolution is then known.
The actual error of the evolved state can therefore be measured.
This allows us to test an a posteriori error bound, i.e., a bound that is computed from the evolution itself, without knowledge of the exact solution.
Error estimates of this kind will be needed in applications such as wave-packet scattering~\cite{Pichler:2016,Rigobello:2021}, where the evolved state does not lie in a known low-dimensional subspace.

\subsection{\label{sec:rte-eom}Equation of motion}
The exact real-time evolution 
\begin{equation}
 \frac{d}{dt}\ket{\eta_{\rm ex}}=-iH\ket{\eta_{\rm ex}}
\end{equation} requires complex wave functions.  
As before, we attempt to approximate the solution to this equation as closely as possible and call the approximate solution $\ket{\eta}$.
In
the following we write $\ket{\eta} = c \ket{\Psi}$ with $c \in \mathbb{C}$ and use the complex wave function $\Psi(\phi;\theta)=\Psi^{(R)}(\phi;\theta^{(R)})+i\,\Psi^{(I)}(\phi;\theta^{(I)})$, where $\Psi^{(R)}$ and $\Psi^{(I)}$ are real wave functions of the form of \cref{eq:ansatz} and $\theta=(\theta^{(R)},\theta^{(I)})$.  Both $c$ and $\theta$ depend on the time $t$, with $c(0)=1$, and as in \cref{sec:ite} the initial parameters are denoted by $\theta_0=\theta(0)$ so that the initial state is $\ket{\Psi(\theta_0)}$.

We now explain the reason for introducing the factor $c$.
The equation of motion is derived as in \cref{sec:ite}, with a single state in place
of the subspace spanned by $N$ states. The velocity $d\ket{\eta}/dt$ can be
split into its component along the state and the part orthogonal to it,
$-iH\ket\eta=-i\langle H\rangle\ket\eta-i(H-\langle H\rangle)\ket\eta$. The first
term only rotates the global phase, at the rate $\langle H\rangle$. It has no
physical effect, and its size depends on an arbitrary unphysical energy offset. In practice it may be much larger than the physical, second term,
whose norm is the energy spread. The variational family is not closed
under multiplication by a phase: the effect of $\varphi$ in $e^{i\varphi}\Psi=(\cos\varphi\,\Psi^{(R)}-\sin\varphi\,\Psi^{(I)})+i(\sin\varphi\,\Psi^{(R)}+\cos\varphi\,\Psi^{(I)})$ cannot be absorbed exactly in a change of parameters of the model. McLachlan's principle would then count the
part of the phase rotation that the parameters cannot follow as a residual and
compromise the physical evolution to reduce it. We therefore parametrize the evolved state as
$\ket{\eta(c,\theta)}=c\ket{\Psi(\theta)}$ with a complex factor $c$~\cite{Yuan:2019,Hackl:2020}, which will be used to
absorb the entire component of the velocity along $\ket\Psi$. 
We found that a complex factor $c$ that can, in addition to the phase, also absorb a change in the norm of the state, stabilizes the time evolution in practice.  We have therefore adopted this choice for the current work.
Since the magnitude of $c$ is a redundant direction for
our choice of parametrization of the states $\ket{\Psi(\theta)}$ it is useful to avoid a drift in the resulting unconstrained direction.  We therefore reset the norm of $\Psi(\theta)$ after every time step of the numerical integration: both $\Psi^{(R)}$ and $\Psi^{(I)}$ are multiplied by the real factor $\|\Psi(\theta_0)\|/\|\Psi(\theta)\|$, and $c$ is divided by it.

Where no arguments are shown, as in $\ket\eta$ and $\ket\Psi$, the current values of $c$ and $\theta$ are meant.
The state $\ket\Psi$ is required to satisfy, as closely as the ansatz permits,
\begin{equation}
\label{eq:rte}
\frac{d}{dt}\ket{\Psi}=-iH\ket{\Psi}+\gamma\ket{\Psi}\,,
\end{equation}
which is the case $N=1$ of \cref{eq:ite} with $H\to iH$ and $\Lambda\to\gamma\in\mathbb{C}$.
Furthermore, we require
\begin{align}
  \label{eq:rte-c}
  \dot c=-\gamma c\,,
\end{align}
which ensures that $\ket\eta=c\ket\Psi$ satisfies $d\ket\eta/dt=-iH\ket\eta$ whenever $\ket\Psi$ satisfies \cref{eq:rte}.
This separates the norm and the global phase from the state~\cite{Yuan:2019,Hackl:2020}.
McLachlan's principle (\cref{sec:var}), which minimizes the norm of the residual vector, then leads to the equation of motion of \cref{sec:eom} for $N=1$ with $\E\to i\E$, a real least-squares problem for the stacked real and imaginary parts, and to $\gamma=\Pm^\dagger(\M\dot\theta+i\E)/\vert|\Pm\vert|_F^2$, the counterpart of \cref{eq:Lambda}.
The residual vector of the physical state is
\begin{equation}
\label{eq:rte-res}
\ket{R}=\Bigl(\frac{d}{dt}+iH\Bigr)\ket{\eta}=c\,(\one-P_\Psi)\Bigl(\frac{d}{dt}\ket{\Psi}+iH\ket{\Psi}\Bigr)\,,
\end{equation}
where $P_\Psi$ is the projector onto $\ket\Psi$.
The second form follows with the value of $\gamma$ obtained from McLachlan's principle, which removes the component along $\ket\Psi$.
The residual vector vanishes if \cref{eq:rte} holds exactly.
Since $d\ket\Psi/dt$ is restricted to the derivatives of the ansatz, this is not possible in general. 

For a state $\ket\Psi$, we write $\|\Psi\|$ for its norm.
With $\|\eta\|=|c|\,\|\Psi\|$, the residual $r$ of \cref{eq:residual} for $N=1$ is given by
\begin{equation}\label{eq:rR}
    r = \frac{\| R \|}{\| \eta \|} \,,
\end{equation}
i.e., the norm of the residual vector relative to $\|\eta\|$.
Since the residual vector is orthogonal to $\ket\eta$, the norm $\|\eta\|$ does not change in time if the equation of motion is evaluated with exact expectation values (\cref{sec:eom}).  However, in this work we use stochastic estimates, which cause small deviations from a constant norm.

\Cref{eq:rte,eq:rte-c} are integrated with the fourth-order Runge--Kutta method with step size $\delta t=0.0025$ and the regulator $\epsilon=10^{-4}$.
For each of the four stages of a step, $N_s=1000$ new samples are drawn from the average of the Born density of the current state and its dilation by a factor $s$,
\begin{equation}
\label{eq:rte-p}
p(\phi;\theta)=\frac12\,\frac{|\Psi(\phi;\theta)|^2}{\|\Psi(\theta)\|^2}+\frac12\,\frac{s^{-L}\,|\Psi(\phi/s;\theta)|^2}{\|\Psi(\theta)\|^2}
\end{equation}
with $s=1.1$.
The second term serves the same purpose as the average over the states in \cref{eq:pmix}: it keeps the sampling density nonzero where the Born density of the current state is small, in particular at its nodes, since the variance of the estimates would otherwise diverge.
The dilated density does not vanish at these nodes in general, and since it is wider, it also samples the tails of the wave function.
Nodes at $\phi=0$ are an exception, since the dilation maps them onto themselves, so that both terms vanish there.
The superposition evolved here has no such nodes.
The dilated density is constructed from the current state alone and therefore follows the state, also when its support moves.
The residual $r$ is evaluated once per step for the velocity that is applied in the step.
This velocity is the weighted average of the velocities of the four stages with the weights of the Runge--Kutta method.
The residual $r$ is evaluated on $N_s$ samples from a second, independent group of Markov chains, so that it is an out-of-sample residual (\cref{sec:invariant}).
It is this residual that is used in the bound below.

\subsection{\label{sec:rte-err}Error bound}
The total error of the real-time evolution has three components: (i) the effects of the residual, i.e., the limitations due to our variational ansatz, (ii) the statistical errors of the estimates, and (iii) the effects of nonzero step size in the time integration.  In this section, we consider the limit of
infinitesimal step size and focus only on the first two components.  We have verified that for our data the integration error is at least two orders of magnitude below the errors discussed in this section.

The error bound to be discussed is the a posteriori bound of Lubich~\cite{Lubich:2008}.
We recall its derivation~\cite{Martinazzo:2020} and determine in \cref{sec:rte-results} by how much the bound overestimates the error.
In this subsection it will be crucial to carefully distinguish between exact and approximate quantities with respect to the real-time evolution.
Let $\ket{\eta_{\rm ex}}=e^{-iHt}\ket{\Psi(\theta_0)}$ be the exact evolution of the initial state and $\ket{\eta}$ be the state that minimizes $r$ of \cref{eq:rR}.
Then $\ket{e}=\ket{\eta}-\ket{\eta_{\rm ex}}$ is the error vector of the evolved state, whose norm $\|e\|$ is referred to as the error.
Since $d\ket{\eta_{\rm ex}}/dt=-iH\ket{\eta_{\rm ex}}$ and, by \cref{eq:rte-res}, $d\ket{\eta}/dt=-iH\ket{\eta}+\ket R$, the error vector satisfies $d\ket e/dt=-iH\ket e+\ket R$ in the limit of vanishing step size.
The statistical errors of the estimates propagate from $\ket R$ to $\ket{e}$.
We now compute the time derivative of $\|e\|^2=\braket{e|e}$.
The term with $H$ does not contribute to it, since $\braket{e|H|e}$ is real, and the error changes only through the component of the residual vector along the error vector,
\begin{equation}
\label{eq:cosalpha}
\frac{d\|e\|}{dt}=\frac{\mathrm{Re}\braket{e|R}}{\|e\|}=\|R\|\cos\alpha\,,\qquad \cos\alpha=\frac{\mathrm{Re}\braket{e|R}}{\|e\|\,\|R\|}\,,
\end{equation}
where $\alpha$ is the Euclidean angle between the residual vector and the error vector.
By definition, the error vanishes at $t=0$.
If we use $\cos\alpha\le1$ and integrate from $t=0$, we obtain the bound
\begin{equation}
\label{eq:B}
\|e\|\le\mathcal{B}\,, \qquad \mathcal{B}=\int_0^t \| R \|\,dt'\approx\int_0^tr\,dt'
\end{equation}
since $\| \eta \| \approx 1$ in \cref{eq:rR}.
For the purpose of estimating the uncertainty of the real-time evolution, the effect of replacing the actual norm $\| \eta \|$ by 1 can be neglected.
The integrand is evaluated along the path of the parameters, so that $\mathcal{B}$ depends on the whole evolution up to the time $t$, and not only on the parameters at this time.

To monitor the real-time evolution, we define the autocorrelation function 
\begin{equation}
    \mathcal{L}(c,\theta)=\frac{\braket{\Psi(\theta_0)|\eta(c,\theta)}}{\|\Psi(\theta_0)\|\,\|\eta(c,\theta)\|}\,.
\end{equation} 
This function satisfies $\mathcal{L}-\mathcal{L}_{\rm ex}=\braket{\Psi(\theta_0)|e}$ if $\|\eta\|=\|\Psi(\theta_0)\|=1$, and the Cauchy--Schwarz inequality then gives $|\mathcal{L}-\mathcal{L}_{\rm ex}|\le\|e\|$.
The expectation value of a bounded observable $\hat A$ is quadratic in the state, and since the difference from its exact value is $\braket{\eta|\hat A|e}+\braket{e|\hat A|\eta_{\rm ex}}$ for normalized states, its error is bounded by $2\|\hat A\|\,\|e\|$.
It should be kept in mind that $r$ is estimated from samples, so that \cref{eq:B} provides an estimate of the bound.
Since the in-sample residual is biased low (\cref{sec:invariant}), which would make the bound too small, the bound is evaluated with the out-of-sample residual, which is affected only by its statistical error.

Because of $\|\eta \| \approx 1$ we have $\|R\| \approx r$, so that by \cref{eq:cosalpha} the error changes at the rate $r\cos\alpha$, which can have either sign, whereas the bound grows at the rate $r$.
The bound is therefore tight only if the residual vector points along the accumulated error vector at all times, $\cos\alpha\approx1$, and it overestimates the error if the two are nearly orthogonal.
A tighter bound, which shows how much of the overestimate is due to the angle $\alpha$, follows from the Cauchy--Schwarz inequality applied to the integral of \cref{eq:cosalpha} with the weight $r$,
\begin{equation}
\label{eq:cos2}
\|e\|\le\langle\cos^2\alpha\rangle_r^{1/2}\,\mathcal{B}\,, \qquad \langle\cos^2\alpha\rangle_r=\frac{1}{\mathcal{B}}\int_0^tr\cos^2\alpha\,dt'\,.
\end{equation}
The factor $\langle\cos^2\alpha\rangle_r^{1/2}\le1$ requires the error vector itself and cannot be measured in an application.
We measure it here, where the exact evolution is known, in order to find out whether the angle $\alpha$ is responsible for the overestimate of the error by the bound.

\subsection{\label{sec:rte-init}Initial state}
The initial state is chosen to approximate the superposition of the lowest two states
\begin{equation}
\label{eq:rte-init}
\frac{1}{\sqrt2}\bigl(\ket{\tilde\Psi_1}+i\ket{\tilde\Psi_2}\bigr)\,,
\end{equation}
referred to as the target in the following. Its exact evolution is known.
Here $\ket{\tilde\Psi_n}$ are the Ritz states of \cref{sec:results} in the labeling of \cref{tab:results}, i.e., the vacuum and the state with one particle at rest.
Since the ansatz of \cref{eq:ansatz} contains the evolution of the free theory exactly (\cref{sec:ansatz}), the free theory tests the algorithm alone, whereas the strong theory also tests the expressivity of the networks.
The initial state is evolved over one period $T=2\pi/(E_2-E_1)$ of the relative phase factor of the two components.
This period is $T=26.7$ in the free and $T=29.3$ in the strong theory.
The exact state is real up to a global phase whenever this factor is $\pm1$, i.e., at the times $t=(n+\frac12)\pi/(E_2-E_1)$, which are referred to as alignment times in the following.
At an alignment time, $\Psi^{(R)}$ and $\Psi^{(I)}$ are proportional to each other, and the parametrization of the state by two real wave functions is then redundant.

The target, a superposition of Ritz states, is a linear combination of the $N$ basis wave functions of the imaginary-time evolution and therefore not of the form of a single wave function of \cref{eq:ansatz}.
In the free theory, the parameters of $\Psi^{(R)}$ and $\Psi^{(I)}$ could instead be chosen analytically such that they represent the exact vacuum and the exact one-particle state.
We nevertheless use the same procedure in both theories.
The initial state is obtained by minimizing the infidelity $1-F$ with the target, $F=|\braket{\Psi|\Psi_{\rm target}}|^2/(\|\Psi\|^2\|\Psi_{\rm target}\|^2)$~\cite{Medvidovic:2021,Sinibaldi:2023,Gravina:2025}.
The minimization starts from two wave functions of the basis of the imaginary-time evolution, the one with the largest overlap with the real part of the target for $\Psi^{(R)}$ and the one with the largest overlap with the imaginary part for $\Psi^{(I)}$.
The minimization itself uses a Gauss--Newton method.

One initial state is prepared from the Ritz states of each of the four runs of \cref{sec:results}, and each initial state is evolved with two different random seeds, which gives eight runs per theory.
The infidelities of the eight initial states are between $7\times10^{-9}$ and $5\times10^{-8}$ in the free and between $1\times10^{-7}$ and $3\times10^{-7}$ in the strong theory (\cref{tab:rte}).
The figures show the first of these runs in each theory, i.e., the initial state of run 0 with the first seed.

\subsection{\label{sec:rte-meas}Measurement of the actual error}
During a run, the parameters $c$ and $\theta$ are stored at intervals of $0.5$ in $t$.
The error $\|e\|$ and $\cos\alpha$ are evaluated afterwards for these stored states, in a separate computation with more samples than are used in the evolution.
The angle $\alpha$ is evaluated with the velocity applied in the step that starts at the stored state.
Both require the exact evolution $\ket{\eta_{\rm ex}}$, which is approximated by a reference evolution $\ket{\eta_{\rm ref}}$ that can be computed, and the accuracy of this reference decides how well the actual error is known.

In the free theory, the exact eigenstates are known, and the reference is the exact evolution of the projection of the initial state onto the subspace spanned by the two eigenstates.
The remainder of the initial state is orthogonal to this subspace, and since $e^{-iHt}$ is unitary and leaves the subspace invariant, it remains orthogonal to it and its norm does not change.
The reference therefore differs from the exact evolution by this norm at all times.
For the four initial states, this norm is measured to be between $2\times10^{-4}$ and $3\times10^{-4}$.
The measured distance from the reference thus differs from the error $\|e\|$ by at most this norm.
We therefore refer to the measured distance as the actual error, with this norm as its uncertainty, which is shown as an error bar in \cref{fig:rteG}.

In the strong theory, the exact evolution is not known, and we approximate it by a reference constructed from the Ritz states and their energies, $\ket{\eta_{\rm ref}}=\sum_nb_ne^{-i\lambda_nt}\ket{\tilde\Psi_n}$, where the $b_n$ are the coefficients of the two Ritz states in the initial state ($|b_n|=2^{-1/2}$).
We show in \cref{app:dref} that its distance from the exact evolution is bounded by
\begin{equation}
\label{eq:dref}
\delta_{\rm ref}(t)=\bigl\|(\one-P_{\tilde\Psi})\ket{\Psi(\theta_0)}\bigr\|+\sum_n|b_n|\min\Bigl\{\sigma_nt,\frac{2\sigma_n}{g_n}\bigl(1+\tfrac14\sigma_n^2t^2\bigr)^{1/2},2\Bigr\}\,,
\end{equation}
where $P_{\tilde\Psi}$ is the projector onto the subspace spanned by the two Ritz states, the $\sigma_n$ are the energy spreads of these Ritz states (\cref{tab:kt}), and $g_n$ is the distance of $\lambda_n$ from the nearest other level of the same field parity.
Only levels of the same field parity enter, since the Ritz states have a definite field parity within the statistical accuracy of its measurement.
The first term in \cref{eq:dref} is the norm of the part of the initial state that is orthogonal to both Ritz states, and $\sigma_n/g_n$ bounds the norm of the part of the Ritz state $n$ that is orthogonal to the exact eigenstate it approximates (\cref{app:dref}).
In the strong theory, the nearest level of the same field parity is the state with two particles at rest for the vacuum and the doublet with $|\ell|=1$ for the state with one particle at rest, so that $g_1=E_3-E_1$ and $g_2=E_4-E_2$.
The bound then rises to $\delta_{\rm ref}=0.02$ within the first four units of time and is constant thereafter.
What is measured is the distance $\|\eta-\eta_{\rm ref}\|$ from this reference, and the actual error differs from it by at most $\delta_{\rm ref}$, which is shown as an error bar in \cref{fig:rteG}.
Since $\delta_{\rm ref}$ is larger than most of the measured distances, the actual error is bounded but not resolved in the strong theory.
The same expression evaluated in the free theory gives $0.003$, an order of magnitude larger than the actual distance of the Ritz reference from the exact evolution there.

It should be emphasized that these ground-truth quantities are not available in an application.
They serve here to assess the reliability and the tightness of the bound of \cref{eq:B}.

The error of the time integration is measured at the stored states of the first run of each theory by comparing one step with two half steps on the same samples, so that the sampling noise does not enter the comparison.
Accumulated over the period, it is below $10^{-7}$ in the strong and $10^{-10}$ in the free theory, and therefore negligible.

\subsection{\label{sec:rte-results}Results}
\begin{figure}[tbp]
\centering
\includegraphics[width=\textwidth]{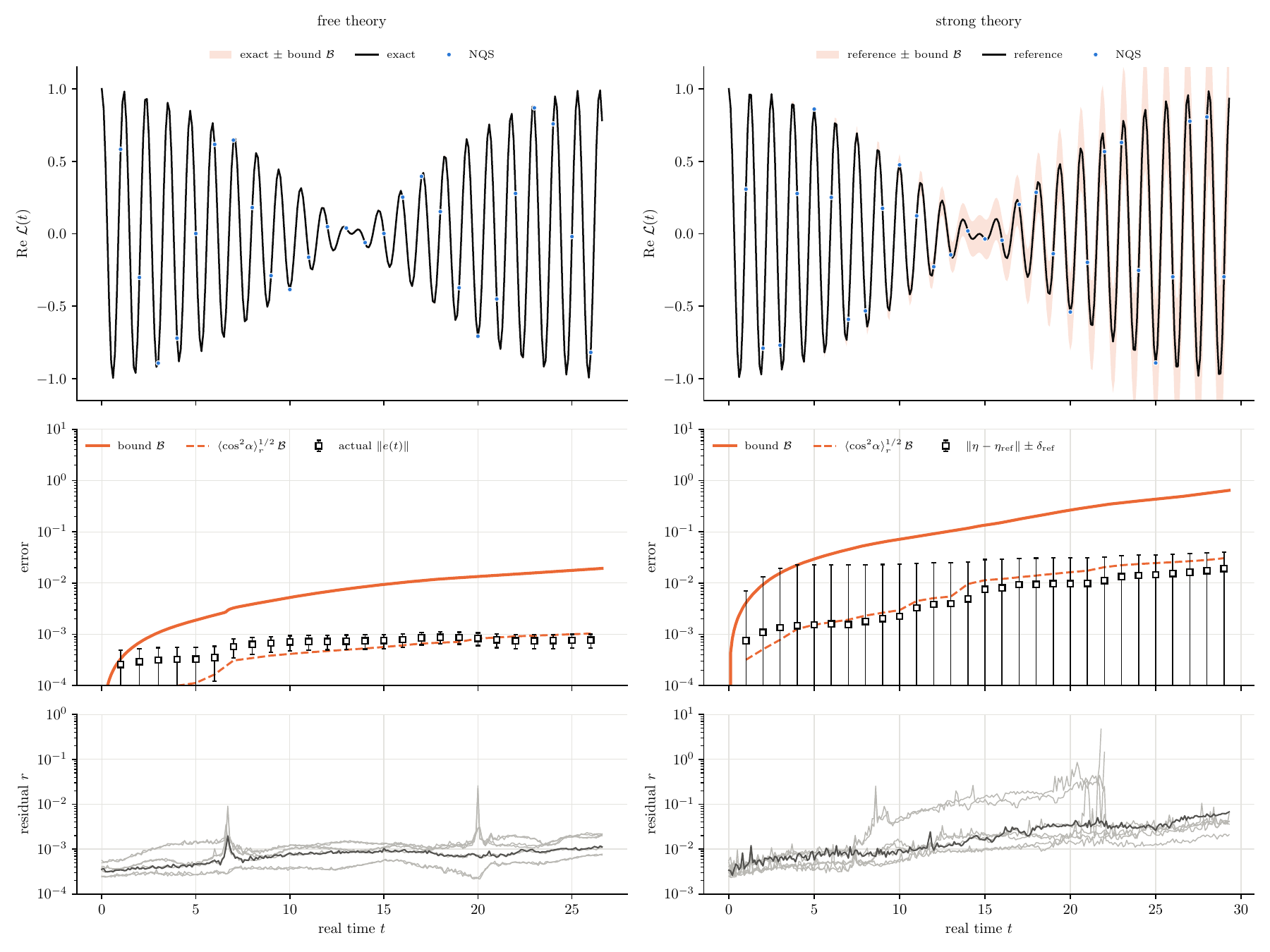}
\caption{\label{fig:rteG}Real-time evolution of the first run of the free theory (left) and of the strong theory (right). Top: real part of the autocorrelation function $\mathcal{L}$ (points, estimated during the evolution) compared to the exact (free) or reference (strong) evolution (line), with the band given by the bound of \cref{eq:B} around it. Middle: the bound $\mathcal{B}$ (solid), the product $\langle\cos^2\alpha\rangle_r^{1/2}\mathcal{B}$ of \cref{eq:cos2} evaluated from the stored states (dashed), and the distance from the exact or reference evolution at the stored states (squares). The error bars are the uncertainty of the reference: the norm of the component of the initial state outside the two exact eigenstates in the free theory, and the bound $\delta_{\rm ref}$ of \cref{eq:dref} in the strong theory. Bottom: out-of-sample residual $r$ of this run (dark) and of the runs from the other three initial states and the second seed (gray), each up to the time at which $r$ first exceeds 1.}
\end{figure}

\begin{figure}[tbp]
\centering
\includegraphics[width=\textwidth]{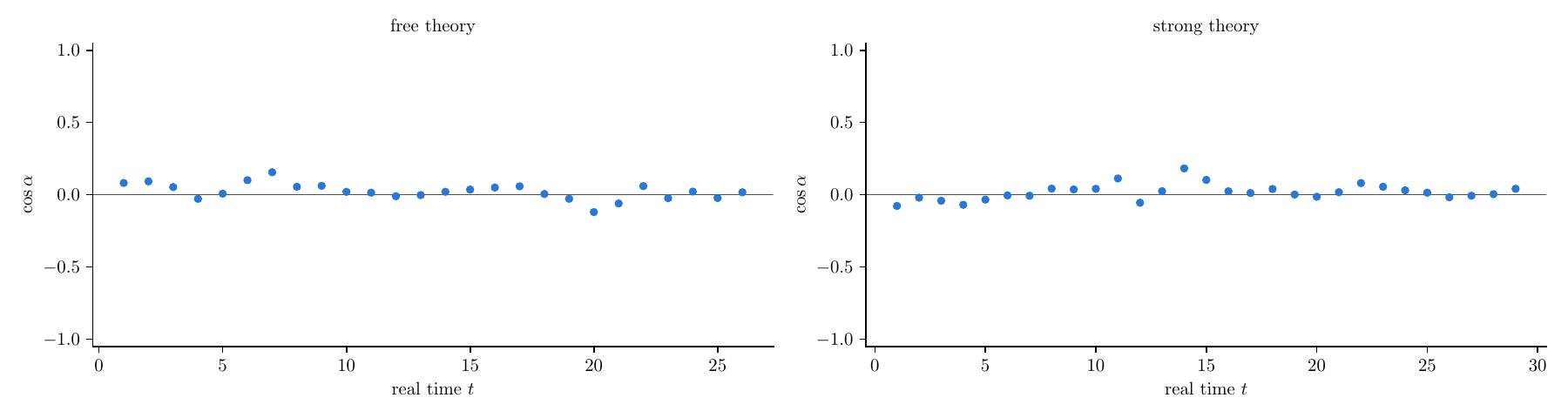}
\caption{\label{fig:rtecos}Cosine of the angle $\alpha$ between the residual vector and the accumulated error vector, \cref{eq:cosalpha}, at the stored states of the runs of \cref{fig:rteG}. The bound of \cref{eq:B} corresponds to $\cos\alpha=1$. In the strong theory, the distance from the reference takes the place of the error.}
\end{figure}

For the first run of each theory, \cref{fig:rteG} shows $\mathcal{L}$, the bound $\mathcal{B}$ of \cref{eq:B}, the measured error, and the residual, and \cref{fig:rtecos} shows $\cos\alpha$.
The results of all runs are listed in \cref{tab:rte}.

In the free theory, the first run follows the exact evolution over the full period.
The actual error grows from $3\times10^{-4}$ to $8\times10^{-4}$, while the bound reaches $\mathcal{B}=0.019$ and thus overestimates the error by a factor of 24.
The error increases most at the first alignment time, $t=6.7$, where the residual rises to four times its value before and after this time for about 0.3 units of time.
For this run, the overestimate of the error by the bound is explained by the angle $\alpha$.
Away from the first alignment time, $|\cos\alpha|\le0.12$, i.e., the residual vector is almost orthogonal to the accumulated error vector, and $\langle\cos^2\alpha\rangle_r^{1/2}=0.06$ at the end of the evolution.
With this factor, the product $\langle\cos^2\alpha\rangle_r^{1/2}\mathcal{B}$ is $0.0010$, close to the actual error.

In the strong theory, the first run follows the reference over the full period.
The distance from the reference grows to $0.011$ at $t=22$ and to $0.019$ at the end of the period, while the bound reaches $\mathcal{B}=0.63$.
Since the actual error is at most the sum of this distance and $\delta_{\rm ref}$, the bound is conservative by at least a factor of 15, and $|\cos\alpha|\le0.18$.

The residuals of the other runs are shown in gray in \cref{fig:rteG}, and the evolutions of the other runs of the strong theory in \cref{fig:rteallstrong} in \cref{app:rteall}.
In the free theory, all runs behave like the first one, and in the strong theory, six of the eight runs do (\cref{tab:rte}).
In the remaining two, which start from the same initial state, the residual is larger by an order of magnitude and eventually exceeds $r=1$; we regard the evolution as failed from this point on and show these runs only up to there.
The bound covers the distance from the reference in all runs.

The bound of \cref{eq:B} thus holds in all runs, and it overestimates the actual error by an order of magnitude or more.
In the free theory, where the actual error is resolved, the product $\langle\cos^2\alpha\rangle_r^{1/2}\mathcal{B}$ of \cref{eq:cos2} is within a factor of about two of the actual error for the initial states of runs 0, 2, and 3, so that the angle $\alpha$ explains most of the overestimate for these initial states.
For the initial state of run 1, the product exceeds the actual error by a factor of 8, so that the angle explains only part of the overestimate there.
Since the factor $\langle\cos^2\alpha\rangle_r^{1/2}$ requires the error itself, it cannot replace the bound in an application.

\begin{table}[tbp]
\centering
\begin{tabular}{@{}llD{.}{.}{1.7}D{.}{.}{1.4}D{.}{.}{1.3}D{.}{.}{4.0}D{.}{.}{1.2}@{}}
\toprule
theory & run & \multicolumn{1}{c}{$1-F$} & \multicolumn{1}{c}{$\|\eta-\eta_{\rm ref}\|$} & \multicolumn{1}{c}{$\mathcal{B}$} & \multicolumn{1}{c}{$\mathcal{B}/\|e\|$} & \multicolumn{1}{c}{$\langle\cos^2\alpha\rangle_r^{1/2}$} \\
\midrule
free & 0, seed 11 & 7.2\times10^{-9} & 0.0008 & 0.019 & 24 & 0.06 \\
 & 0, seed 12 & 7.2\times10^{-9} & 0.0007 & 0.019 & 25 & 0.06 \\
 & 1, seed 11 & 1.7\times10^{-8} & 0.0014 & 0.034 & 24 & 0.35 \\
 & 1, seed 12 & 1.7\times10^{-8} & 0.0015 & 0.033 & 23 & 0.36 \\
 & 2, seed 11 & 9.6\times10^{-9} & 0.0017 & 0.029 & 17 & 0.11 \\
 & 2, seed 12 & 9.6\times10^{-9} & 0.0017 & 0.029 & 17 & 0.13 \\
 & 3, seed 11 & 5.3\times10^{-8} & 0.0003 & 0.010 & 30 & 0.05 \\
 & 3, seed 12 & 5.3\times10^{-8} & 0.0003 & 0.010 & 31 & 0.05 \\
\midrule
strong & 0, seed 11 & 1.3\times10^{-7} & 0.0191 & 0.625 & \ge15 & 0.05 \\
 & 0, seed 12 & 1.3\times10^{-7} & 0.0148 & 0.583 & \ge16 & 0.06 \\
 & 1, seed 11$^\dagger$ & 3.1\times10^{-7} & 0.0936 & 2.126 & \ge18 & 0.14 \\
 & 1, seed 12$^\dagger$ & 3.1\times10^{-7} & 0.0819 & 1.992 & \ge19 & 0.06 \\
 & 2, seed 11 & 1.5\times10^{-7} & 0.0134 & 0.395 & \ge12 & 0.06 \\
 & 2, seed 12 & 1.5\times10^{-7} & 0.0063 & 0.285 & \ge11 & 0.06 \\
 & 3, seed 11 & 1.6\times10^{-7} & 0.0128 & 0.470 & \ge14 & 0.04 \\
 & 3, seed 12 & 1.6\times10^{-7} & 0.0209 & 0.757 & \ge19 & 0.22 \\
\bottomrule
\end{tabular}

\caption{\label{tab:rte}Real-time runs. For each initial state, labeled by the imaginary-time run that provides its Ritz states, and each random seed, the table lists the infidelity $1-F$ of the initial state, the distance from the exact (free theory) or reference (strong theory) evolution and the bound $\mathcal{B}$ at the last stored state, their ratio, and the factor $\langle\cos^2\alpha\rangle_r^{1/2}$ of \cref{eq:cos2}. In the strong theory, the ratio is the lower limit $\mathcal{B}/(\|\eta-\eta_{\rm ref}\|+\delta_{\rm ref})$. The runs marked $\dagger$ are shown up to the time at which the residual first exceeds $r=1$, $t=21.8$ and $22.0$; their entries are for the last stored state with integer $t$, i.e., $t=21$ and $22$.}
\end{table}

%=====================================================================================================================
\section{\label{sec:prior}Relation to previous work}
Different parts of the method described in \cref{sec:ite,sec:energies,sec:ansatz,sec:rte} were developed in different fields of research.
Here we relate them to previous work and state which elements are new.
For NQS, the simultaneous optimization of several states through the subspace they span was introduced in Ref.~\cite{Pfau:2024}.
Reference~\cite{Hendry:2025} formulates it on the Grassmannian, i.e., on the manifold of $N$-dimensional subspaces, as the generalization of stochastic reconfiguration from a single state to a subspace.
Related multi-state approaches are described in Refs.~\cite{Ma:2025,Tsuchimochi:2023}.
The evolution of a subspace is the continuous-time analog of subspace (simultaneous) iteration in numerical linear algebra~\cite{Bauer:1957,Rutishauser:1970,Saad:2011}.
In physics, the simultaneous imaginary-time evolution of a set of states goes back to the imaginary time step method for the Hartree--Fock problem~\cite{Davies:1980}, and related block relaxation schemes are used for vibrational spectra in the multiconfiguration time-dependent Hartree method~\cite{Doriol:2008}.
In exact expectation values, the equation of motion, \cref{eq:eom}, coincides with the one of Ref.~\cite{Hendry:2025}.
For $N=1$ and the Born density, it reduces to stochastic reconfiguration~\cite{BeccaSorella:2017,Carleo:2017}.
The basis-change matrix $\Lambda$ is then a single number, which plays the role of the energy shift in the variational imaginary-time evolution of Ref.~\cite{McArdle:2019}.
However, our sampling density differs from the one of Refs.~\cite{Pfau:2024,Hendry:2025}, in which $N$-tuples of configurations are sampled from a determinant density, while we sample single configurations from the density of \cref{eq:pmix}, which for orthonormal states is the guiding density of state-averaged variational Monte Carlo~\cite{Filippi:2009,Cuzzocrea:2020} (see also Refs.~\cite{Pathak:2021,Gao:2026}).
In the NQS literature, variational equations of motion of this type are commonly referred to as the time-dependent variational principle (TDVP).
Temple-type lower bounds have been evaluated with variational Monte Carlo~\cite{Alexander:2002}, but to our knowledge they have not been used for NQS so far.
A Rayleigh--Ritz problem in a basis of trial states projected in imaginary time underlies the correlation-function Monte Carlo method of Ref.~\cite{Ceperley:1988}, and the relation of the GEVP of lattice QCD to Rayleigh--Ritz and Lanczos methods is discussed in Refs.~\cite{Wagman:2025,Hackett:2025,Ostmeyer:2025,Abbott:2026}.
For the spectrum, four elements are new to our knowledge: the derivation of the equation of motion from McLachlan's principle with an explicit basis-change matrix, which defines the residual and the relative residual of the evolution of a subspace (\cref{sec:eom}); the stationarity of this equation at an invariant subspace for every set of samples and every sampling density, which is guaranteed by the subtraction of all components within $\Sp$ (\cref{sec:invariant}); the control of the basis by a penalty on the motion of the states within the subspace (\cref{sec:basis}); and the identification of the evolved NQS subspace with the basis of interpolating operators in the derivative form of the GEVP of lattice QCD (\cref{sec:gevpqcd}).

The ansatz of \cref{sec:ansatz} combines known ingredients, which are cited there, and its only element specific to this work is the construction that contains the wave functions of the vacuum and of the one-particle states of the free theory exactly.

For the real-time evolution, the norm and the global phase are separated from the state by a complex factor as in Refs.~\cite{Yuan:2019,Hackl:2020}, and the initial state is fitted by minimizing the infidelity, as in Refs.~\cite{Medvidovic:2021,Sinibaldi:2023,Gravina:2025}.
For $N=1$, the relative residual coincides with the TDVP error of Refs.~\cite{Schmitt:2020,Hofmann:2022}.
The out-of-sample residual is related to the validation error of Ref.~\cite{Hofmann:2022}, in which the velocity determined on one set of samples is inserted into the equation of motion estimated on another.
The a posteriori bound of Lubich~\cite{Lubich:2008} is stated for variational dynamics in Refs.~\cite{Martinazzo:2020,Salioni:2026}, and its integrand, the residual, is monitored in NQS evolutions~\cite{Schmitt:2020,Hofmann:2022,Salioni:2026}.
The bound has been compared with the actual error for quantum-circuit ans\"atze on a few qubits, where it was found to be nearly tight~\cite{Zoufal:2023}.
For the real-time evolution, two elements are new to our knowledge: the comparison of the a posteriori bound with the actual error of an NQS evolution, and the measurement of the angle between the residual vector and the accumulated error vector, which explains why the bound overestimates the error (\cref{sec:rte-results}).
%=====================================================================================================================
\section{\label{sec:concl}Conclusions}
The results of this paper show that, for a real scalar lattice field theory in $1+1$ dimensions, neural quantum states provide energies and real-time evolutions whose uncertainties can be quantified and checked against independent results.
We regard this as a first step toward a Hamiltonian, NQS-based formulation of lattice QCD that could complement the Euclidean path integral with real-time evolution.

For the spectrum, a subspace of several NQS is evolved in imaginary time and the Hamiltonian is diagonalized in this subspace, which corresponds to the GEVP of lattice QCD with the NQS subspace in the role of the basis of interpolating operators.
The systematic uncertainty is given by the Kato--Temple bound, which is quadratic in the error of the state and holds under the assumption that the levels are identified correctly.
The excitation energies obtained in this way agree with the exact values in the free theory and with a dedicated EPI computation in all three theories.

For the real-time evolution, the a posteriori bound given by the integrated residual of the equation of motion is not violated in any run, but overestimates the error by approximately an order of magnitude.
The reason for the overestimate is that the residual vector is largely orthogonal to the accumulated error vector.
A factor that accounts for this angle explains the overestimate fully for some initial states and partly for others, but it requires the error itself and cannot be used in an application.
Sharper a posteriori estimates, for example dual-weighted residual estimates, in which the residual vector is weighted with an approximation of the error direction~\cite{Estep:1995,Becker:2001}, would therefore pay off.
The bound does not include the error of the time integration, which we have studied separately and found to be negligible.
In the strong theory, the evolution from one of the four initial states fails before the end of the period.
The failure is signaled by the residual itself, which grows by an order of magnitude and exceeds $r=1$, so that it would also be detected in an application.

Only a single volume was studied, and the implementation does not yet scale to large volumes.
A method intended for four-dimensional gauge theories must have a cost per sample that grows close to linearly with the volume, whereas the evaluation of the Laplacian currently grows quadratically and the solution of the linear system for $\dot\theta$ cubically in the number of parameters.
Both can be reduced to close to linear growth by means of the locality of the convolutions~\cite{Gu:2026,Winter:2026}, iterative or sample-space solvers~\cite{Chen:2024minsr,Rende:2024}, and networks whose number of parameters does not grow with the volume.
Moreover, the gaps that enter the Kato--Temple widths shrink as the number of states below a fixed energy grows, which calls for subspaces restricted to symmetry sectors.
Finally, the required number of samples as a function of the volume has not been studied.
The next steps are the extension to higher dimensions and to gauge theories, where gauge-equivariant architectures~\cite{Luo:2021,Luo:2022,Apte:2024,Spriggs:2025,Favoni:2022,Lehner:2023,Lehner:2024,Pfahler:2026}, provide a starting point, and the application of the real-time evolution to cases without a known solution, such as the scattering of wave packets, for which reliable a posteriori error estimates are indispensable.

\begin{acknowledgments}
This work is funded in part by the German Academic Scholarship Foundation.
It is also funded in part by the German Research Foundation (DFG) through the grant ``PUNCH4NFDI --- Teilchen, Universum, Kerne und Hadronen f\"ur die NFDI'' (project 460248186).
% The authors gratefully acknowledge the Gauss Centre for Supercomputing e.V.\ (www.gauss-centre.eu) for providing access to the GCS Supercomputer JUPITER at J\"ulich Supercomputing Centre (JSC).
We acknowledge the use of Anthropic's Claude Opus 5.5 and Claude Fable 5.2 both in the data-production pipeline and the composition of the manuscript.
The authors have independently verified all results of the paper and contents of the manuscript.
\end{acknowledgments}

\appendix
\crefalias{section}{appendix}
\crefalias{subsection}{appendix}
\section{\label{app:impl}Implementation details}
The weights and biases of $\mathrm{NN}^{(m)}$ and $\mathrm{NN}^{(s)}$ are initialized randomly, with mean $0$ and a spread that decreases as the inverse square root of the number of inputs of a neuron.
The exception is the output bias of $\mathrm{NN}^{(s)}$, which is set to 1 together with $u=0$, so that $S$ fluctuates around 1.
The envelope is initialized to $2^{-|\phi|^2}$ with $k_d$ chosen accordingly.

The hybrid Monte Carlo algorithm is combined with radial updates $\phi\to e^{\xi}\phi$ with normally distributed $\xi$~\cite{Temmen:2025}.
The acceptance probability of a radial update includes the Jacobian $e^{L\xi}$.
All computations are performed in double precision.

After the evolution, the Ritz vectors are determined from the non-symmetric GEVP with $G$ and $\Hm$ summed over 20 sets of $N_s=4000$ samples from new chains.
The energies and energy spreads of the Ritz states so defined are then measured with \cref{eq:cv} on independent samples, and their quantum numbers, the expectation values of $\hat T_1$ and $\hat P_s$, are measured on the same samples with the corresponding expressions.
For this purpose, four further groups of 4000 chains provide 20 sets of samples each, i.e., 80 sets in total.
The entries of \cref{tab:results,tab:kt,tab:resultsall} are the means of the 80 values, and their statistical errors are obtained from the spread within each group, combined over the four groups.
The second-order shift of $\lambda_n$ for $n>1$ by admixtures of lower Ritz states (\cref{sec:cv}) is estimated from the matrices $v^\dagger\Pm'^\dagger\E'v$ and $v^\dagger\Pm'^\dagger\Pm'v$ on these sets.
It is below $2\times10^{-9}$, $4\times10^{-8}$, and $6\times10^{-8}$ in the free, weak, and strong theory, which is negligible compared with the Kato--Temple widths.

The quoted infidelities of the initial states of the real-time evolution (\cref{sec:rte-init}) are estimated with samples from the mixture of the densities of the fitted wave function and of the target.

\section{\label{app:ite}Full results of excitation energies in ITE}
The excitation energies discussed in \cref{sec:results}, for all four imaginary-time runs of each theory, are listed in \cref{tab:resultsall}.

\begin{table}[tbp]
\centering
\adjustbox{max width=\textwidth, max totalheight=0.85\textheight}{\begin{tabular}{@{}ccccD{.}{.}{1.14}D{.}{.}{1.13}D{.}{.}{2.2}@{}}
\toprule
$|\ell|$ & $\hat P_s$ & $n$ & run & \multicolumn{1}{c}{$\lambda_n-\lambda_1$} & \multicolumn{1}{c}{reference} & \multicolumn{1}{c}{pull} \\
\midrule
\multicolumn{7}{@{}l}{\emph{free}} \\
0 & $-$ & 2 & 0 & 0.2357011(11)^{+7}_{-12} & 0.2357023 & -0.89 \\
 &  & 2 & 1 & 0.2357008(12)^{+11}_{-21} &  & -0.91 \\
 &  & 2 & 2 & 0.2357020(9)^{+5}_{-11} &  & -0.29 \\
 &  & 2 & 3 & 0.2357025(12)^{+9}_{-16} &  & +0.14 \\
0 & $+$ & 3 & 0 & 0.4714033(17)^{+7}_{-43} & 0.4714045 & -0.69 \\
 &  & 3 & 1 & 0.4714041(15)^{+11}_{-20} &  & -0.23 \\
 &  & 3 & 2 & 0.4714068(13)^{+5}_{-22} &  & +0.90 \\
 &  & 3 & 3 & 0.4714038(12)^{+9}_{-15} &  & -0.47 \\
0 & $-$ & 4 & 0 & 0.7071070(20)^{+7}_{-84} & 0.7071068 & +0.02 \\
 &  & 4 & 1 & 0.7071057(16)^{+11}_{-80} &  & -0.55 \\
 &  & 4 & 2 & 0.7071066(18)^{+5}_{-84} &  & -0.10 \\
 &  & 4 & 3 & 0.7071043(14)^{+9}_{-64} &  & -1.55 \\
1 & $-$ & 5 & 0 & 0.8008390(12)^{+7}_{-19} & 0.8008383 & +0.30 \\
 &  & 6 & 0 & 0.8008390(15)^{+7}_{-41} &  & +0.16 \\
 &  & 5 & 1 & 0.8008390(11)^{+11}_{-20} &  & +0.30 \\
 &  & 6 & 1 & 0.8008367(13)^{+11}_{-21} &  & -0.95 \\
 &  & 5 & 2 & 0.8008397(12)^{+5}_{-26} &  & +0.50 \\
 &  & 6 & 2 & 0.8008398(11)^{+5}_{-20} &  & +0.66 \\
 &  & 5 & 3 & 0.8008373(11)^{+9}_{-11} &  & -0.69 \\
 &  & 6 & 3 & 0.8008368(12)^{+9}_{-13} &  & -1.01 \\
\midrule
\multicolumn{7}{@{}l}{\emph{weak}} \\
0 & $-$ & 2 & 0 & 0.287778(4)^{+6}_{-11} & 0.28754(37)(44) & +0.42 \\
 &  & 2 & 1 & 0.287775(5)^{+8}_{-16} &  & +0.42 \\
 &  & 2 & 2 & 0.287775(6)^{+27}_{-41} &  & +0.41 \\
 &  & 2 & 3 & 0.287775(4)^{+10}_{-17} &  & +0.42 \\
0 & $+$ & 3 & 0 & 0.591944(6)^{+6}_{-42} & 0.5918(14)(24) & +0.06 \\
 &  & 3 & 1 & 0.591938(6)^{+8}_{-43} &  & +0.06 \\
 &  & 3 & 2 & 0.591928(7)^{+27}_{-76} &  & +0.05 \\
 &  & 3 & 3 & 0.591934(7)^{+10}_{-50} &  & +0.05 \\
1 & $-$ & 4 & 0 & 0.817722(5)^{+6}_{-64} & 0.81825(67)(68) & -0.55 \\
 &  & 5 & 0 & 0.817724(4)^{+6}_{-57} &  & -0.55 \\
 &  & 4 & 1 & 0.817721(5)^{+8}_{-68} &  & -0.55 \\
 &  & 5 & 1 & 0.817724(4)^{+8}_{-54} &  & -0.55 \\
 &  & 4 & 2 & 0.81771(1)^{+3}_{-24} &  & -0.57 \\
 &  & 5 & 2 & 0.81773(1)^{+3}_{-22} &  & -0.54 \\
 &  & 4 & 3 & 0.817723(4)^{+10}_{-89} &  & -0.55 \\
 &  & 5 & 3 & 0.817715(6)^{+10}_{-91} &  & -0.56 \\
\midrule
\multicolumn{7}{@{}l}{\emph{strong}} \\
0 & $-$ & 2 & 0 & 0.214232(8)^{+48}_{-82} & 0.21409(29)(54) & +0.23 \\
 &  & 2 & 1 & 0.214229(7)^{+52}_{-54} &  & +0.23 \\
 &  & 2 & 2 & 0.214210(7)^{+52}_{-44} &  & +0.20 \\
 &  & 2 & 3 & 0.214232(8)^{+45}_{-55} &  & +0.23 \\
0 & $+$ & 3 & 0 & 0.54501(1)^{+5}_{-17} & 0.5487(10)(72) & -0.50 \\
 &  & 3 & 1 & 0.54503(2)^{+5}_{-27} &  & -0.50 \\
 &  & 3 & 2 & 0.54498(1)^{+5}_{-11} &  & -0.50 \\
 &  & 3 & 3 & 0.54503(1)^{+4}_{-11} &  & -0.50 \\
1 & $-$ & 4 & 0 & 0.79787(1)^{+5}_{-21} & 0.7982(07)(25) & -0.11 \\
 &  & 5 & 0 & 0.79787(1)^{+5}_{-22} &  & -0.12 \\
 &  & 4 & 1 & 0.79789(1)^{+5}_{-23} &  & -0.11 \\
 &  & 5 & 1 & 0.79788(1)^{+5}_{-22} &  & -0.11 \\
 &  & 4 & 2 & 0.79787(1)^{+5}_{-23} &  & -0.12 \\
 &  & 5 & 2 & 0.79787(1)^{+5}_{-24} &  & -0.12 \\
 &  & 4 & 3 & 0.79788(1)^{+4}_{-25} &  & -0.11 \\
 &  & 5 & 3 & 0.79789(1)^{+4}_{-27} &  & -0.11 \\
\bottomrule
\end{tabular}
}
\caption{\label{tab:resultsall}Excitation energies $\lambda_n-\lambda_1$ of the Ritz states $n$ for the individual runs, with statistical error and Kato--Temple widths $^{+\Delta_1}_{-\Delta_n}$ (\cref{eq:ktdiff}) in units of the last digit, compared to the exact values (free theory) and to the EPI values of \cref{tab:epi} with statistical and systematic errors (weak and strong theories). The levels are labeled by the momentum index $|\ell|$ and the field parity $\hat P_s$. In the free theory they are, in the order of the table, the states with one, two, and three particles at rest and the one-particle doublet with $|\ell|=1$ (\cref{tab:free}), which has two Ritz states per run. The pull is defined in the text.}
\end{table}

\section{\label{app:dref}Distance of the reference evolution from the exact evolution}
The reference evolution of \cref{sec:rte-meas} is useful only if its distance from the exact evolution can be bounded by measured quantities, and the energy spreads and gaps of the Ritz states turn out to suffice.
The bound $\delta_{\rm ref}$ of \cref{eq:dref} combines two estimates for the evolution of a single Ritz state, capped by the trivial bound 2.
The first estimate holds without any assumption on the spectrum but grows linearly in time, and the second estimate requires the same identification of the levels as the Kato--Temple widths of \cref{sec:bounds} but remains small at all times that we consider.

The initial state $\ket{\Psi(\theta_0)}$ is normalized, and the two Ritz states $\ket{\tilde\Psi_1}$ and $\ket{\tilde\Psi_2}$ are orthonormal by construction, see \cref{eq:gevp}.
The initial state can therefore be decomposed as
\begin{equation}
\label{eq:dref-split}
\ket{\Psi(\theta_0)}=\sum^2_{n=1} b_n\ket{\tilde\Psi_n}+\ket\rho\,,\qquad b_n=\braket{\tilde\Psi_n|\Psi(\theta_0)}\,,\qquad \ket\rho=(\one-P_{\tilde\Psi})\ket{\Psi(\theta_0)}\,,
\end{equation}
where $P_{\tilde\Psi}$ is the projector onto the two-dimensional subspace spanned by $\ket{\tilde\Psi_1}$ and $\ket{\tilde\Psi_2}$.
Therefore the remainder $\ket\rho$ is orthogonal to both Ritz states.
It is nonzero because the initial state only approximates the target of \cref{eq:rte-init}, and its norm is at most $\sqrt{1-F}$, since the target lies in the subspace spanned by the Ritz states.
The exact evolution applies $e^{-iHt}$ to all terms, whereas the reference evolves each Ritz state with the phase $e^{-i\lambda_nt}$ of its Ritz energy and omits the remainder, so that
\begin{equation}
\ket{\eta_{\rm ex}}-\ket{\eta_{\rm ref}}=e^{-iHt}\ket\rho+\sum_nb_n\bigl(e^{-iHt}-e^{-i\lambda_nt}\bigr)\ket{\tilde\Psi_n}\,.
\end{equation}
At $t=0$, the evolved state $\ket\eta$ and the exact evolution $\ket{\eta_{\rm ex}}$ both equal the initial state $\ket{\Psi(\theta_0)}$, since $c(0)=1$, whereas the reference differs from it by $\ket\rho$.
Since $e^{-iHt}$ is unitary, the first term has the norm $\|\rho\|$ at all times, and the triangle inequality gives
\begin{equation}
\label{eq:dref-tri}
\|\eta_{\rm ex}-\eta_{\rm ref}\|\le\|\rho\|+\sum_n|b_n|\,d_n(t)\,,\qquad d_n(t)=\bigl\|\bigl(e^{-iHt}-e^{-i\lambda_nt}\bigr)\ket{\tilde\Psi_n}\bigr\|\,.
\end{equation}
The term $\|\rho\|$ is the first term of \cref{eq:dref}, and it remains to bound the deviation $d_n(t)$ of a single Ritz state from the evolution with its Ritz energy.
In the following, we omit the index $n$ and write $\ket{\tilde\Psi}$ for the normalized Ritz state, $\lambda$ for its energy, and $\sigma=\|(H-\lambda)\ket{\tilde\Psi}\|$ for its energy spread.

The first estimate considers the state $e^{i\lambda t}e^{-iHt}\ket{\tilde\Psi}$, whose distance from its initial value $\ket{\tilde\Psi}$ is $d(t)$.
Its time derivative is $-ie^{i\lambda t}e^{-iHt}(H-\lambda)\ket{\tilde\Psi}$, which has the norm $\sigma$ at all times, so that
\begin{equation}
\label{eq:dref-short}
d(t)\le\sigma t\,.
\end{equation}
This is the bound of \cref{eq:B} applied to the reference evolution, whose residual vector is $(H-\lambda)\ket{\tilde\Psi}$ up to a phase.
It uses no property of the spectrum, but it grows without limit.

The second estimate uses the exact eigenstate that the Ritz state approximates.
We assume that the open interval $(\lambda-g,\lambda+g)$ contains exactly one eigenvalue $E$ of $H$ whose eigenstates overlap with $\ket{\tilde\Psi}$.
The Ritz state is then decomposed as
\begin{equation}
\ket{\tilde\Psi}=\cos\vartheta\,\ket{E}+\sin\vartheta\,\ket\chi\,,\qquad 0\le\vartheta\le\pi/2\,,
\end{equation}
where $\ket{E}$ is the normalized projection of $\ket{\tilde\Psi}$ onto the eigenspace of $E$, and $\ket\chi$ is a normalized superposition of eigenstates whose eigenvalues lie outside the interval.
Since $(H-\lambda)\ket\chi$ is orthogonal to $\ket{E}$, the squared energy spread is the sum of the contributions of the two components,
\begin{equation}
\label{eq:dref-sin}
\sigma^2=\cos^2\vartheta\,(E-\lambda)^2+\sin^2\vartheta\,\|(H-\lambda)\ket{\chi}\|^2\ge g^2\sin^2\vartheta\,,
\end{equation}
where the inequality holds because all eigenstates that contribute to $\ket\chi$ have eigenvalues at a distance of at least $g$ from $\lambda$.
The admixture of other eigenstates is thus bounded by $\sin\vartheta\le\sigma/g$.
The distance of the Ritz energy from $E$ is bounded as in the derivation of the Kato--Temple bound.
For every eigenvalue $E'$ of $H$ other than $E$, the factors $E'-E$ and $E'-\lambda\mp g$ do not have opposite signs, so that the operators $(H-E)(H-\lambda\mp g)$ have no negative eigenvalues on the eigenstates that contribute to $\ket{\tilde\Psi}$.
Their expectation values in $\ket{\tilde\Psi}$, which are $\sigma^2\mp g(\lambda-E)$ since $\lambda$ is the expectation value of $H$ in $\ket{\tilde\Psi}$ (\cref{eq:cv}), are therefore non-negative, and
\begin{equation}
\label{eq:dref-E}
|\lambda-E|\le\frac{\sigma^2}{g}\,.
\end{equation}
Under the exact evolution, the component along $\ket{E}$ only acquires the phase $e^{-iEt}$, and $e^{-iHt}\ket\chi$ remains orthogonal to $\ket{E}$.
The two components therefore contribute separately to $d(t)$,
\begin{equation}
d(t)^2=\cos^2\vartheta\,\bigl|e^{-iEt}-e^{-i\lambda t}\bigr|^2+\sin^2\vartheta\,\bigl\|\bigl(e^{-iHt}-e^{-i\lambda t}\bigr)\ket{\chi}\bigr\|^2\le(E-\lambda)^2t^2+4\sin^2\vartheta\,,
\end{equation}
where we have used $|e^{-iEt}-e^{-i\lambda t}|\le|E-\lambda|\,t$ and $\|(e^{-iHt}-e^{-i\lambda t})\ket{\chi}\|\le2$.
With \cref{eq:dref-sin,eq:dref-E}, the second estimate is
\begin{equation}
\label{eq:dref-long}
d(t)\le\frac{2\sigma}{g}\Bigl(1+\tfrac14\sigma^2t^2\Bigr)^{1/2}\,.
\end{equation}
It remains close to $2\sigma/g$ as long as $\sigma t\ll1$, since the phase of the eigenstate component deviates only at the rate $|\lambda-E|$, which is of second order in $\sigma$.
Finally, since $d(t)$ is the distance between two normalized states, we have $d(t)\le2$ at all times so that the bound does not grow beyond this value.

All three estimates hold at all times, and inserting the smallest of them into \cref{eq:dref-tri} gives \cref{eq:dref}.
The first is the smaller one for $t<2/g$, approximately, and the second thereafter, which is why $\delta_{\rm ref}$ rises within the first few units of time and is nearly constant afterwards, as long as $\sigma t\ll1$, which holds over the period considered here ($\sigma T\le0.15$).
For much longer times, it grows linearly as $\sigma^2t/g$, the phase error caused by the deviation of the Ritz energy from the exact eigenvalue.

\section{\label{app:rteall}Real-time evolution of the other runs in the strong theory}
\begin{figure*}[p]
\centering
\includegraphics[width=\textwidth]{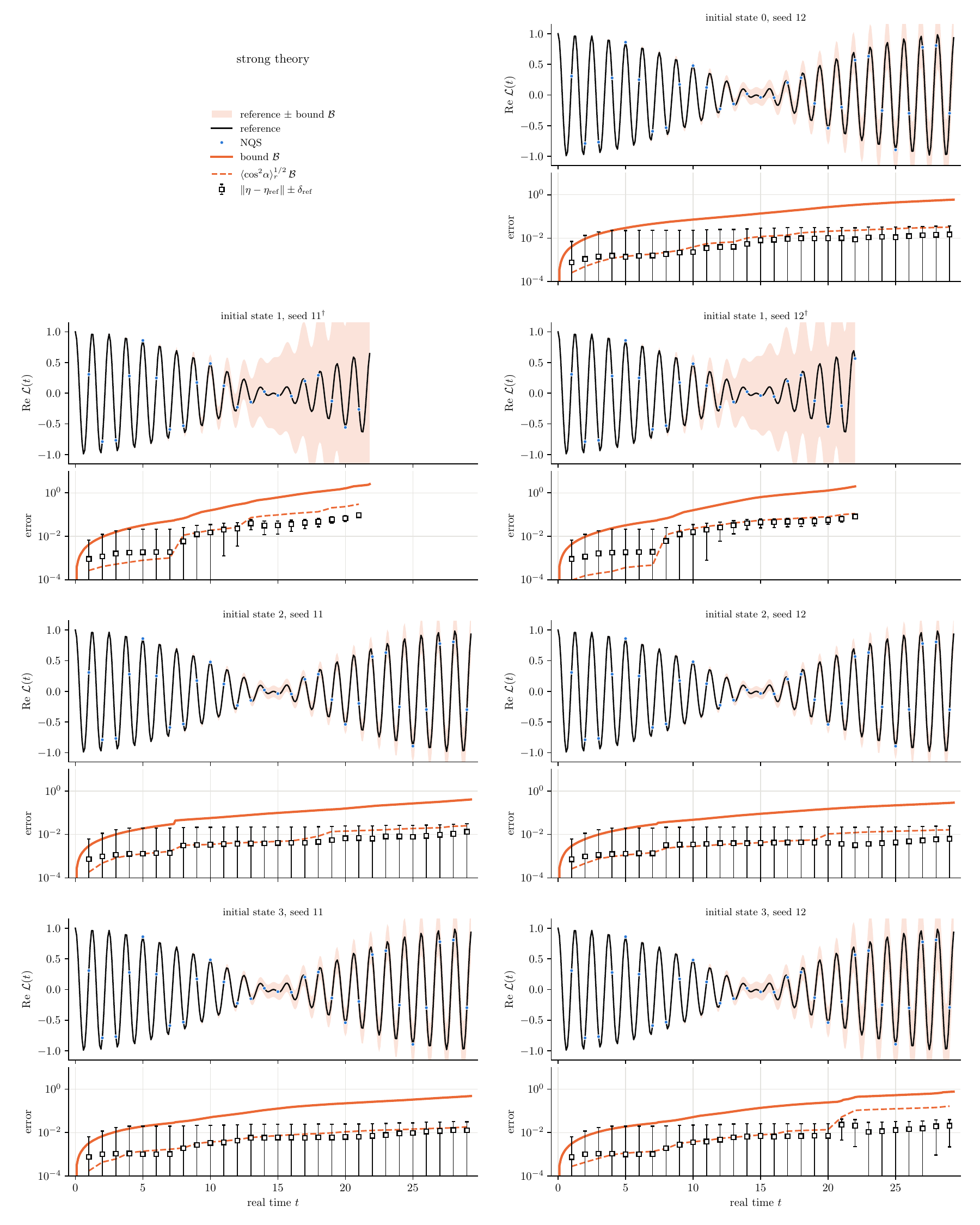}
\caption{\label{fig:rteallstrong}Real-time evolution of the other seven runs of the strong theory, labeled by the imaginary-time run that provides the Ritz states of the initial state and by the random seed. For each run, the upper panel shows the real part of the autocorrelation function $\mathcal{L}$ and the lower panel the bound, the product $\langle\cos^2\alpha\rangle_r^{1/2}\mathcal{B}$ of \cref{eq:cos2}, and the distance from the reference evolution with its uncertainty $\delta_{\rm ref}$, as in the top and middle rows of \cref{fig:rteG}. The runs marked $\dagger$ are shown up to the time at which the residual first exceeds $r=1$.}
\end{figure*}

\Cref{fig:rteallstrong} shows the autocorrelation function, the bound, and the distance from the reference evolution for the seven runs of the strong theory that are not shown in \cref{fig:rteG}, in the same form as the top and middle rows of that figure.
The two runs from the initial state of run 1 are shown up to the time at which the residual first exceeds $r=1$ (\cref{sec:rte-results}).
In the free theory, all runs behave like the one shown in \cref{fig:rteG}.

\bibliography{paper}

@article{Park:2020yug,
  author  = {Park, Chae-Yeun and Kastoryano, Michael J.},
  title   = {Geometry of learning neural quantum states},
  journal = {Phys. Rev. Res.},
  volume  = {2},
  number  = {2},
  pages   = {023232},
  year    = {2020},
  doi     = {10.1103/PhysRevResearch.2.023232},
  eprint  = {1910.11163},
  archivePrefix = {arXiv},
}

@article{McLachlan:1964,
  author  = {McLachlan, A. D.},
  title   = {A variational solution of the time-dependent {S}chr\"odinger equation},
  journal = {Mol. Phys.},
  volume  = {8},
  pages   = {39--44},
  year    = {1964},
  doi     = {10.1080/00268976400100041},
}

@book{BeccaSorella:2017,
  author    = {Becca, Federico and Sorella, Sandro},
  title     = {Quantum {M}onte {C}arlo Approaches for Correlated Systems},
  publisher = {Cambridge University Press},
  address   = {Cambridge},
  year      = {2017},
  doi       = {10.1017/9781316417041},
}

@article{Carleo:2017,
  author  = {Carleo, Giuseppe and Troyer, Matthias},
  title   = {Solving the quantum many-body problem with artificial neural networks},
  journal = {Science},
  volume  = {355},
  pages   = {602--606},
  year    = {2017},
  doi     = {10.1126/science.aag2302},
  eprint  = {1606.02318},
  archivePrefix = {arXiv},
}

@article{McArdle:2019,
  author  = {McArdle, Sam and Jones, Tyson and Endo, Suguru and Li, Ying and Benjamin, Simon C. and Yuan, Xiao},
  title   = {Variational ansatz-based quantum simulation of imaginary time evolution},
  journal = {npj Quantum Inf.},
  volume  = {5},
  pages   = {75},
  year    = {2019},
  doi     = {10.1038/s41534-019-0187-2},
  eprint  = {1804.03023},
  archivePrefix = {arXiv},
}

@article{Pfau:2024,
  author  = {Pfau, David and Axelrod, Simon and Sutterud, Halvard and von Glehn, Ingrid and Spencer, James S.},
  title   = {Accurate computation of quantum excited states with neural networks},
  journal = {Science},
  volume  = {385},
  pages   = {eadn0137},
  year    = {2024},
  doi     = {10.1126/science.adn0137},
  eprint  = {2308.16848},
  archivePrefix = {arXiv},
}

@article{Hendry:2025,
  author  = {Hendry, Douglas and Sinibaldi, Alessandro and Carleo, Giuseppe},
  title   = {{G}rassmann variational {M}onte {C}arlo with neural wave functions},
  journal = {Phys. Rev. B},
  volume  = {114},
  pages   = {134404},
  year    = {2026},
  doi     = {10.1103/l8mr-567g},
  eprint  = {2507.10287},
  archivePrefix = {arXiv},
}

@article{Ma:2025,
  author  = {Ma, Yixuan and Liu, Chang and Li, Weikang and Zhang, Shun-Yao and Duan, L.-M. and Wu, Yukai and Deng, Dong-Ling},
  title   = {Solving excited states for long-range interacting trapped ions with neural networks},
  journal = {Sci. Bull.},
  volume  = {71},
  pages   = {3881--3887},
  year    = {2026},
  doi     = {10.1016/j.scib.2026.06.049},
  eprint  = {2506.08594},
  archivePrefix = {arXiv},
}

@article{Tsuchimochi:2023,
  author  = {Tsuchimochi, Takashi and Ryo, Yoohee and Tsang, Siu Chung and Ten-no, Seiichiro L.},
  title   = {Multi-state quantum simulations via model-space quantum imaginary time evolution},
  journal = {npj Quantum Inf.},
  volume  = {9},
  pages   = {113},
  year    = {2023},
  doi     = {10.1038/s41534-023-00780-y},
  eprint  = {2206.04494},
  archivePrefix = {arXiv},
}

@article{Michael:1985,
  author  = {Michael, C.},
  title   = {Adjoint sources in lattice gauge theory},
  journal = {Nucl. Phys. B},
  volume  = {259},
  pages   = {58--76},
  year    = {1985},
  doi     = {10.1016/0550-3213(85)90297-4},
}

@article{Luscher:1990,
  author  = {L\"uscher, Martin and Wolff, Ulli},
  title   = {How to calculate the elastic scattering matrix in two-dimensional quantum field theories by numerical simulation},
  journal = {Nucl. Phys. B},
  volume  = {339},
  pages   = {222--252},
  year    = {1990},
  doi     = {10.1016/0550-3213(90)90540-T},
}

@article{Blossier:2009,
  author  = {Blossier, Benoit and Della Morte, Michele and von Hippel, Georg and Mendes, Tereza and Sommer, Rainer},
  title   = {On the generalized eigenvalue method for energies and matrix elements in lattice field theory},
  journal = {JHEP},
  volume  = {04},
  number  = {4},
  pages   = {094},
  year    = {2009},
  doi     = {10.1088/1126-6708/2009/04/094},
  eprint  = {0902.1265},
  archivePrefix = {arXiv},
}

@article{Hylleraas:1930,
  author  = {Hylleraas, Egil A. and Undheim, Bjarne},
  title   = {Numerische {B}erechnung der 2{S}-{T}erme von {O}rtho- und {P}ar-{H}elium},
  journal = {Z. Phys.},
  volume  = {65},
  pages   = {759--772},
  year    = {1930},
  doi     = {10.1007/BF01397263},
}

@article{MacDonald:1933,
  author  = {MacDonald, J. K. L.},
  title   = {Successive Approximations by the {R}ayleigh-{R}itz Variation Method},
  journal = {Phys. Rev.},
  volume  = {43},
  pages   = {830--833},
  year    = {1933},
  doi     = {10.1103/PhysRev.43.830},
}

@article{Weinstein:1934,
  author  = {Weinstein, D. H.},
  title   = {Modified {R}itz Method},
  journal = {Proc. Natl. Acad. Sci. USA},
  volume  = {20},
  pages   = {529--532},
  year    = {1934},
  doi     = {10.1073/pnas.20.9.529},
}

@article{Temple:1928,
  author  = {Temple, G.},
  title   = {The theory of {R}ayleigh's principle as applied to continuous systems},
  journal = {Proc. R. Soc. Lond. A},
  volume  = {119},
  pages   = {276--293},
  year    = {1928},
  doi     = {10.1098/rspa.1928.0098},
}

@article{Kato:1949,
  author  = {Kato, Tosio},
  title   = {On the Upper and Lower Bounds of Eigenvalues},
  journal = {J. Phys. Soc. Jpn.},
  volume  = {4},
  pages   = {334--339},
  year    = {1949},
  doi     = {10.1143/JPSJ.4.334},
}

@article{Schmitt:2020,
  author  = {Schmitt, Markus and Heyl, Markus},
  title   = {Quantum Many-Body Dynamics in Two Dimensions with Artificial Neural Networks},
  journal = {Phys. Rev. Lett.},
  volume  = {125},
  pages   = {100503},
  year    = {2020},
  doi     = {10.1103/PhysRevLett.125.100503},
  eprint  = {1912.08828},
  archivePrefix = {arXiv},
}

@article{Hofmann:2022,
  author  = {Hofmann, Damian and Fabiani, Giammarco and Mentink, Johan H. and Carleo, Giuseppe and Sentef, Michael A.},
  title   = {Role of stochastic noise and generalization error in the time propagation of neural-network quantum states},
  journal = {SciPost Phys.},
  volume  = {12},
  pages   = {165},
  year    = {2022},
  doi     = {10.21468/SciPostPhys.12.5.165},
  eprint  = {2105.01054},
  archivePrefix = {arXiv},
}

@article{Yuan:2019,
  author  = {Yuan, Xiao and Endo, Suguru and Zhao, Qi and Li, Ying and Benjamin, Simon C.},
  title   = {Theory of variational quantum simulation},
  journal = {Quantum},
  volume  = {3},
  pages   = {191},
  year    = {2019},
  doi     = {10.22331/q-2019-10-07-191},
  eprint  = {1812.08767},
  archivePrefix = {arXiv},
}

@inproceedings{Cohen:2016,
  author    = {Cohen, Taco and Welling, Max},
  title     = {Group Equivariant Convolutional Networks},
  booktitle = {Proceedings of The 33rd International Conference on Machine Learning},
  series    = {Proceedings of Machine Learning Research},
  volume    = {48},
  pages     = {2990--2999},
  year      = {2016},
  eprint    = {1602.07576},
  archivePrefix = {arXiv},
}

@article{Nightingale:2001,
  author  = {Nightingale, M. P. and Melik-Alaverdian, Vilen},
  title   = {Optimization of Ground- and Excited-State Wave Functions and van der {W}aals Clusters},
  journal = {Phys. Rev. Lett.},
  volume  = {87},
  pages   = {043401},
  year    = {2001},
  doi     = {10.1103/PhysRevLett.87.043401},
  eprint  = {physics/0010066},
  archivePrefix = {arXiv},
}

@article{Duane:1987,
  author  = {Duane, Simon and Kennedy, A. D. and Pendleton, Brian J. and Roweth, Duncan},
  title   = {Hybrid {M}onte {C}arlo},
  journal = {Phys. Lett. B},
  volume  = {195},
  pages   = {216--222},
  year    = {1987},
  doi     = {10.1016/0370-2693(87)91197-X},
}

@article{Medvidovic:2023,
  author  = {Medvidovi\'c, Matija and Sels, Dries},
  title   = {Variational Quantum Dynamics of Two-Dimensional Rotor Models},
  journal = {PRX Quantum},
  volume  = {4},
  pages   = {040302},
  year    = {2023},
  doi     = {10.1103/PRXQuantum.4.040302},
  eprint  = {2212.11289},
}

@article{Temmen:2025,
  author  = {Temmen, Finn L. and Berkowitz, Evan and Kennedy, Anthony and Luu, Thomas and Ostmeyer, Johann and Yu, Xinhao},
  title   = {Fully ergodic simulations using radial updates},
  journal = {Phys. Rev. B},
  volume  = {112},
  pages   = {045134},
  year    = {2025},
  doi     = {10.1103/9zst-bvmk},
  eprint  = {2504.01575},
}

@article{Martinazzo:2020,
  author  = {Martinazzo, Rocco and Burghardt, Irene},
  title   = {Local-in-Time Error in Variational Quantum Dynamics},
  journal = {Phys. Rev. Lett.},
  volume  = {124},
  pages   = {150601},
  year    = {2020},
  doi     = {10.1103/PhysRevLett.124.150601},
  eprint  = {1907.00841},
}

@article{Zoufal:2023,
  author  = {Zoufal, Christa and Sutter, David and Woerner, Stefan},
  title   = {Error bounds for variational quantum time evolution},
  journal = {Phys. Rev. Appl.},
  volume  = {20},
  pages   = {044059},
  year    = {2023},
  doi     = {10.1103/PhysRevApplied.20.044059},
  eprint  = {2108.00022},
}

@article{Sinibaldi:2023,
  author  = {Sinibaldi, Alessandro and Giuliani, Clemens and Carleo, Giuseppe and Vicentini, Filippo},
  title   = {Unbiasing time-dependent Variational {M}onte {C}arlo by projected quantum evolution},
  journal = {Quantum},
  volume  = {7},
  pages   = {1131},
  year    = {2023},
  doi     = {10.22331/q-2023-10-10-1131},
  eprint  = {2305.14294},
  archivePrefix = {arXiv},
}

@article{Luscher:2001up,
  author  = {L\"uscher, Martin and Weisz, Peter},
  title   = {Locality and exponential error reduction in numerical lattice gauge theory},
  journal = {JHEP},
  volume  = {09},
  pages   = {010},
  year    = {2001},
  eprint  = {hep-lat/0108014},
  doi     = {10.1088/1126-6708/2001/09/010}
}

@article{Wan:2026blur,
  author  = {Wan, Zhou-Quan and Wiersema, Roeland and Zhang, Shiwei},
  title   = {Removing nodal and support-mismatch pathologies in Variational {M}onte {C}arlo via blurred sampling},
  journal = {Phys. Rev. X},
  volume  = {16},
  pages   = {031059},
  year    = {2026},
  doi     = {10.1103/jrn5-gv19},
  eprint  = {2603.18148}
}

@article{Gravina:2025,
  author  = {Gravina, Luca and Savona, Vincenzo and Vicentini, Filippo},
  title   = {Neural Projected Quantum Dynamics: a systematic study},
  journal = {Quantum},
  volume  = {9},
  pages   = {1803},
  year    = {2025},
  doi     = {10.22331/q-2025-07-22-1803},
  eprint  = {2410.10720}
}

@inproceedings{He:2016,
  author    = {He, Kaiming and Zhang, Xiangyu and Ren, Shaoqing and Sun, Jian},
  title     = {Deep Residual Learning for Image Recognition},
  booktitle = {Proceedings of the IEEE Conference on Computer Vision and Pattern Recognition (CVPR)},
  pages     = {770--778},
  year      = {2016},
  doi       = {10.1109/CVPR.2016.90}
}

@article{Rovira:2025, author={Rovira, M. and Perry, R. J. and Parre{\~n}o, A.}, title={A Variational Approach to Quantum Field Theory}, journal={PoS}, volume={QNP2024}, pages={036}, year={2025}, doi={10.22323/1.465.0036}, eprint={2409.17887}}

@article{Choo:2018, author={Choo, Kenny and Carleo, Giuseppe and Regnault, Nicolas and Neupert, Titus}, title={Symmetries and Many-Body Excitations with Neural-Network Quantum States}, journal={Phys. Rev. Lett.}, volume={121}, pages={167204}, year={2018}, doi={10.1103/PhysRevLett.121.167204}, eprint={1807.03325}}

@article{Szabo:2020, author={Szab{\'o}, Attila and Castelnovo, Claudio}, title={Neural network wave functions and the sign problem}, journal={Phys. Rev. Res.}, volume={2}, pages={033075}, year={2020}, doi={10.1103/PhysRevResearch.2.033075}, eprint={2002.04613}}

@article{Gu:2026, author={Gu, Yuntian and Han, Zeyao and Li, Wenrui and Xiao, Zhiyu and Xiang, Tao and Qin, Mingpu and Wang, Liwei and Lv, Dingshun}, title={Pareto Frontier of Neural Quantum States: Scalable, Affordable, and Accurate Convolutional Backflow for Strongly Correlated Lattice Fermions}, journal={PRX Intelligence}, volume={1}, pages={023001}, year={2026}, doi={10.1103/2kq2-5g5q}, eprint={2604.25775}}

@article{Winter:2026, author={Winter, Lucas and Nunnenkamp, Andreas}, title={{DysonNet}: Constant-Time Local Updates for Neural Quantum States}, journal={arXiv e-prints}, year={2026}, eprint={2603.11189}}

@article{Bauer:1957, author={Bauer, Friedrich L.}, title={Das {V}erfahren der {T}reppeniteration und verwandte {V}erfahren zur {L}{\"o}sung algebraischer {E}igenwertprobleme}, journal={Z. Angew. Math. Phys.}, volume={8}, pages={214--235}, year={1957}, doi={10.1007/BF01600502}}

@article{Rutishauser:1970, author={Rutishauser, Heinz}, title={Simultaneous iteration method for symmetric matrices}, journal={Numer. Math.}, volume={16}, pages={205--223}, year={1970}, doi={10.1007/BF02219773}}

@book{Saad:2011, author={Saad, Yousef}, title={Numerical Methods for Large Eigenvalue Problems}, edition={Revised}, publisher={SIAM}, address={Philadelphia}, year={2011}, doi={10.1137/1.9781611970739}}

@article{Filippi:2009, author={Filippi, Claudia and Zaccheddu, Maurizio and Buda, Francesco}, title={Absorption Spectrum of the Green Fluorescent Protein Chromophore: A Difficult Case for ab Initio Methods?}, journal={J. Chem. Theory Comput.}, volume={5}, pages={2074--2087}, year={2009}, doi={10.1021/ct900227j}}

@article{Cuzzocrea:2020, author={Cuzzocrea, Alice and Scemama, Anthony and Briels, Wim J. and Moroni, Saverio and Filippi, Claudia}, title={Variational Principles in Quantum {M}onte {C}arlo: The Troubled Story of Variance Minimization}, journal={J. Chem. Theory Comput.}, volume={16}, pages={4203--4212}, year={2020}, doi={10.1021/acs.jctc.0c00147}, eprint={2002.05951}}

@article{Pathak:2021, author={Pathak, Shivesh and Busemeyer, Brian and Rodrigues, Jo{\~a}o N. B. and Wagner, Lucas K.}, title={Excited states in variational {M}onte {C}arlo using a penalty method}, journal={J. Chem. Phys.}, volume={154}, pages={034101}, year={2021}, doi={10.1063/5.0030949}, eprint={2009.13556}}

@article{Gao:2026, author={Gao, Nicholas and Grutschus, Till and No{\'e}, Frank and G{\"u}nnemann, Stephan}, title={Excited {P}faffians: Generalized Neural Wave Functions Across Structure and State}, journal={arXiv e-prints}, year={2026}, eprint={2603.14515}}

@article{Blunt:2018, author={Blunt, Nick S. and Alavi, Ali and Booth, George H.}, title={Nonlinear biases, stochastically sampled effective {H}amiltonians, and spectral functions in quantum {M}onte {C}arlo methods}, journal={Phys. Rev. B}, volume={98}, pages={085118}, year={2018}, doi={10.1103/PhysRevB.98.085118}, eprint={1806.02579}}

@article{Alexander:2002, author={Alexander, S. A. and Coldwell, R. L.}, title={Computing upper and lower bounds using {M}onte {C}arlo methods}, journal={Int. J. Quantum Chem.}, volume={89}, pages={489--493}, year={2002}, doi={10.1002/qua.10320}}

@article{Chen:2024minsr, author={Chen, Ao and Heyl, Markus}, title={Empowering deep neural quantum states through efficient optimization}, journal={Nat. Phys.}, volume={20}, pages={1476--1481}, year={2024}, doi={10.1038/s41567-024-02566-1}, eprint={2302.01941}}

@article{Rende:2024, author={Rende, Riccardo and Viteritti, Luciano Loris and Bardone, Lorenzo and Becca, Federico and Goldt, Sebastian}, title={A simple linear algebra identity to optimize large-scale neural network quantum states}, journal={Commun. Phys.}, volume={7}, pages={260}, year={2024}, doi={10.1038/s42005-024-01732-4}, eprint={2310.05715}}

@book{Lubich:2008, author={Lubich, Christian}, title={From Quantum to Classical Molecular Dynamics: Reduced Models and Numerical Analysis}, series={Zurich Lectures in Advanced Mathematics}, publisher={European Mathematical Society}, address={Z{\"u}rich}, year={2008}, doi={10.4171/067}}

@article{Hackl:2020, author={Hackl, Lucas and Guaita, Tommaso and Shi, Tao and Haegeman, Jutho and Demler, Eugene and Cirac, J. Ignacio}, title={Geometry of variational methods: dynamics of closed quantum systems}, journal={SciPost Phys.}, volume={9}, pages={048}, year={2020}, doi={10.21468/SciPostPhys.9.4.048}, eprint={2004.01015}}

@article{Becker:2001, author={Becker, Roland and Rannacher, Rolf}, title={An optimal control approach to a posteriori error estimation in finite element methods}, journal={Acta Numer.}, volume={10}, pages={1--102}, year={2001}, doi={10.1017/S0962492901000010}}

@article{Estep:1995, author={Estep, Donald}, title={A Posteriori Error Bounds and Global Error Control for Approximation of Ordinary Differential Equations}, journal={SIAM J. Numer. Anal.}, volume={32}, pages={1--48}, year={1995}, doi={10.1137/0732001}}

@article{Salioni:2026, author={Salioni, Raffaele and Martinazzo, Rocco and Galli, Davide Emilio and Apostoli, Christian}, title={Adaptive quantum dynamics with the time-dependent variational {M}onte {C}arlo method}, journal={Phys. Rev. B}, volume={113}, pages={014408}, year={2026}, doi={10.1103/qz9c-rrvh}, eprint={2506.08575}}

@article{Medvidovic:2021, author={Medvidovi{\'c}, Matija and Carleo, Giuseppe}, title={Classical variational simulation of the {Q}uantum {A}pproximate {O}ptimization {A}lgorithm}, journal={npj Quantum Inf.}, volume={7}, pages={101}, year={2021}, doi={10.1038/s41534-021-00440-z}, eprint={2009.01760}}

@article{Wilson:1974sk, author={Wilson, Kenneth G.}, title={Confinement of quarks}, journal={Phys. Rev. D}, volume={10}, pages={2445--2459}, year={1974}, doi={10.1103/PhysRevD.10.2445}}

@article{Kogut:1975, author={Kogut, John and Susskind, Leonard}, title={Hamiltonian formulation of {W}ilson's lattice gauge theories}, journal={Phys. Rev. D}, volume={11}, pages={395--408}, year={1975}, doi={10.1103/PhysRevD.11.395}}

@article{FLAG:2024, author={Aoki, Y. and others}, collaboration={Flavour Lattice Averaging Group (FLAG)}, title={{FLAG} Review 2024}, journal={Phys. Rev. D}, volume={113}, pages={014508}, year={2026}, doi={10.1103/nfzp-p5dn}, eprint={2411.04268}}

@article{Aliberti:2025, author={Aliberti, R. and others}, title={The anomalous magnetic moment of the muon in the {S}tandard {M}odel: an update}, journal={Phys. Rept.}, volume={1143}, pages={1--158}, year={2025}, doi={10.1016/j.physrep.2025.08.002}, eprint={2505.21476}}

@article{Banuls:2020, author={Ba{\~n}uls, Mari Carmen and Cichy, Krzysztof}, title={Review on novel methods for lattice gauge theories}, journal={Rep. Prog. Phys.}, volume={83}, pages={024401}, year={2020}, doi={10.1088/1361-6633/ab6311}, eprint={1910.00257}}

@article{Bauer:2023, author={Bauer, Christian W. and others}, title={Quantum Simulation for High-Energy Physics}, journal={PRX Quantum}, volume={4}, pages={027001}, year={2023}, doi={10.1103/PRXQuantum.4.027001}, eprint={2204.03381}}

@article{Luo:2021, author={Luo, Di and Carleo, Giuseppe and Clark, Bryan K. and Stokes, James}, title={Gauge Equivariant Neural Networks for Quantum Lattice Gauge Theories}, journal={Phys. Rev. Lett.}, volume={127}, pages={276402}, year={2021}, doi={10.1103/PhysRevLett.127.276402}, eprint={2012.05232}}

@inproceedings{deForcrand:2010, author={de Forcrand, Philippe}, title={Simulating {QCD} at finite density}, booktitle={Proceedings of the XXVII International Symposium on Lattice Field Theory (LAT2009)}, series={PoS}, volume={LAT2009}, pages={010}, year={2009}, doi={10.22323/1.091.0010}, eprint={1005.0539}}

@article{Saito:2018, author={Saito, Hiroki and Kato, Masaya}, title={Machine learning technique to find quantum many-body ground states of bosons on a lattice}, journal={J. Phys. Soc. Jpn.}, volume={87}, pages={014001}, year={2018}, doi={10.7566/JPSJ.87.014001}, eprint={1709.05468}}

@article{Lange:2024, author={Lange, Hannah and Van de Walle, Anka and Abedinnia, Atiye and Bohrdt, Annabelle}, title={From architectures to applications: a review of neural quantum states}, journal={Quantum Sci. Technol.}, volume={9}, pages={040501}, year={2024}, doi={10.1088/2058-9565/ad7168}, eprint={2402.09402}}

@article{Luo:2022, author={Luo, Di and Yuan, Shunyue and Stokes, James and Clark, Bryan K.}, title={Gauge Equivariant Neural Networks for 2+1{D} {U}(1) Gauge Theory Simulations in {H}amiltonian Formulation}, journal={arXiv e-prints}, year={2022}, eprint={2211.03198}}

@article{Apte:2024, author={Apte, Anuj and Ashmore, Anthony and Cordova, Clay and Huang, Tzu-Chen}, title={Deep learning lattice gauge theories}, journal={Phys. Rev. B}, volume={110}, pages={165133}, year={2024}, doi={10.1103/PhysRevB.110.165133}, eprint={2405.14830}}

@article{Spriggs:2025, author={Spriggs, Thomas and Greplova, Eliska and Carrasquilla, Juan and Nys, Jannes}, title={Accurate ground states of {SU}(2) lattice gauge theory in 2+1{D} and 3+1{D}}, journal={Phys. Rev. Lett.}, volume={136}, pages={101902}, year={2026}, doi={10.1103/wsk2-qcvy}, eprint={2509.12323}}

@article{Luo:2023, author={Luo, Di and Chen, Zhuo and Hu, Kaiwen and Zhao, Zhizhen and Hur, Vera Mikyoung and Clark, Bryan K.}, title={Gauge-invariant and anyonic-symmetric autoregressive neural network for quantum lattice models}, journal={Phys. Rev. Res.}, volume={5}, pages={013216}, year={2023}, doi={10.1103/PhysRevResearch.5.013216}, eprint={2101.07243}}

@article{Rouxinol:2026a, author={Rouxinol, Gabriel and Bender, Julian and Emonts, Patrick and Grossi, Michele and Halimeh, Jad C.}, title={Quantum Phase Diagram of the 2+1{D} Untruncated {SU}(2) Lattice Gauge Theory with Dynamical Fermions}, journal={arXiv e-prints}, year={2026}, eprint={2607.26132}}

@article{Rouxinol:2026b, author={Rouxinol, Gabriel and Bender, Julian and Grossi, Michele and Emonts, Patrick and Halimeh, Jad C.}, title={Neural quantum states for non-{A}belian lattice gauge theories with dynamical fermions}, journal={arXiv e-prints}, year={2026}, eprint={2607.26131}}

@article{Chen:2022, author={Chen, Zhuo and Luo, Di and Hu, Kaiwen and Clark, Bryan K.}, title={Simulating 2+1{D} Lattice Quantum Electrodynamics at Finite Density with Neural Flow Wavefunctions}, journal={arXiv e-prints}, year={2022}, eprint={2212.06835}}

@article{Lin:2024, author={Lin, Joshua and Luo, Di and Yao, Xiaojun and Shanahan, Phiala E.}, title={Real-time dynamics of the {S}chwinger model as an open quantum system with neural density operators}, journal={JHEP}, volume={06}, number={6}, pages={211}, year={2024}, doi={10.1007/JHEP06(2024)211}, eprint={2402.06607}}

@article{Braga:2026, author={Braga, Kevin and Sato, Nobuo and Szczepaniak, Adam P.}, title={Variational neural network approach to {QFT} in the field basis}, journal={Phys. Lett. B}, volume={873}, pages={140183}, year={2026}, doi={10.1016/j.physletb.2026.140183}, eprint={2508.00173}}

@article{Bedaque:2026, author={Bedaque, Paulo F. and Kumar, Hersh and Rajawat, Suryansh and Ridgway, Gregory}, title={Neural Wavefunctions in Quantum Field Theory {I}: Asymptotic Freedom}, journal={arXiv e-prints}, year={2026}, eprint={2606.20791}}

@misc{Park:2026, author={Park, Daeho}, title={Neural Spectroscopy Reveals Structure from a Learned Vacuum}, year={2026}, howpublished={Research Square preprint}, doi={10.21203/rs.3.rs-9575599/v1}}

@article{Favoni:2022, author={Favoni, Matteo and Ipp, Andreas and M{\"u}ller, David I. and Schuh, Daniel}, title={Lattice Gauge Equivariant Convolutional Neural Networks}, journal={Phys. Rev. Lett.}, volume={128}, pages={032003}, year={2022}, doi={10.1103/PhysRevLett.128.032003}, eprint={2012.12901}}

@article{Lehner:2023, author={Lehner, Christoph and Wettig, Tilo}, title={Gauge-equivariant neural networks as preconditioners in lattice {QCD}}, journal={Phys. Rev. D}, volume={108}, pages={034503}, year={2023}, doi={10.1103/PhysRevD.108.034503}, eprint={2302.05419}}

@article{Lehner:2024, author={Lehner, Christoph and Wettig, Tilo}, title={Gauge-equivariant pooling layers for preconditioners in lattice {QCD}}, journal={Phys. Rev. D}, volume={110}, pages={034517}, year={2024}, doi={10.1103/PhysRevD.110.034517}, eprint={2304.10438}}

@inproceedings{Pfahler:2026, author={Pfahler, Simon and Kn{\"u}ttel, Daniel and Lehner, Christoph and Wettig, Tilo}, title={A novel gauge-equivariant neural-network architecture for preconditioners in lattice {QCD}}, booktitle={Proceedings of the 42nd International Symposium on Lattice Field Theory (LATTICE2025)}, series={PoS}, volume={LATTICE2025}, pages={027}, year={2026}, doi={10.22323/1.518.0027}, eprint={2602.23840}}

@article{Torlai:2018, author={Torlai, Giacomo and Mazzola, Guglielmo and Carrasquilla, Juan and Troyer, Matthias and Melko, Roger and Carleo, Giuseppe}, title={Neural-network quantum state tomography}, journal={Nat. Phys.}, volume={14}, pages={447--450}, year={2018}, doi={10.1038/s41567-018-0048-5}, eprint={1703.05334}}

@article{Wagman:2025, author={Wagman, Michael L.}, title={Lanczos Algorithm, the Transfer Matrix, and the Signal-to-Noise Problem}, journal={Phys. Rev. Lett.}, volume={134}, pages={241901}, year={2025}, doi={10.1103/pcvc-734h}, eprint={2406.20009}}

@article{Hackett:2025, author={Hackett, Daniel C. and Wagman, Michael L.}, title={Block {L}anczos algorithm for lattice {QCD} spectroscopy and matrix elements}, journal={Phys. Rev. D}, volume={112}, pages={014514}, year={2025}, doi={10.1103/fp74-q35q}, eprint={2412.04444}}

@article{Ostmeyer:2025, author={Ostmeyer, Johann and Sen, Aniket and Urbach, Carsten}, title={On the equivalence of {P}rony and {L}anczos methods for {E}uclidean correlation functions}, journal={Eur. Phys. J. A}, volume={61}, pages={26}, year={2025}, doi={10.1140/epja/s10050-025-01495-8}, eprint={2411.14981}}

@article{Abbott:2026, author={Abbott, Ryan and Hackett, Daniel C. and Fleming, George T. and Pefkou, Dimitra A. and Wagman, Michael L.}, title={Filtered {R}ayleigh-{R}itz and the {P}rony-{R}itz equivalence class}, journal={Phys. Rev. E}, volume={114}, pages={015302}, year={2026}, doi={10.1103/w8h9-rr32}, eprint={2503.17357}}

@article{Milsted:2013, author={Milsted, Ashley and Haegeman, Jutho and Osborne, Tobias J.}, title={Matrix product states and variational methods applied to critical quantum field theory}, journal={Phys. Rev. D}, volume={88}, pages={085030}, year={2013}, doi={10.1103/PhysRevD.88.085030}, eprint={1302.5582}}

@article{Rychkov:2015, author={Rychkov, Slava and Vitale, Lorenzo G.}, title={Hamiltonian truncation study of the $\phi^4$ theory in two dimensions}, journal={Phys. Rev. D}, volume={91}, pages={085011}, year={2015}, doi={10.1103/PhysRevD.91.085011}, eprint={1412.3460}}

@article{Martyn:2023, author={Martyn, John M. and Najafi, Khadijeh and Luo, Di}, title={Variational Neural-Network Ansatz for Continuum Quantum Field Theory}, journal={Phys. Rev. Lett.}, volume={131}, pages={081601}, year={2023}, doi={10.1103/PhysRevLett.131.081601}}

@article{Pichler:2016, author={Pichler, T. and Dalmonte, M. and Rico, E. and Zoller, P. and Montangero, S.}, title={Real-Time Dynamics in {U}(1) Lattice Gauge Theories with Tensor Networks}, journal={Phys. Rev. X}, volume={6}, pages={011023}, year={2016}, doi={10.1103/PhysRevX.6.011023}}

@article{Rigobello:2021, author={Rigobello, Marco and Notarnicola, Simone and Magnifico, Giuseppe and Montangero, Simone}, title={Entanglement generation in (1+1){D} {QED} scattering processes}, journal={Phys. Rev. D}, volume={104}, pages={114501}, year={2021}, doi={10.1103/PhysRevD.104.114501}}

@article{Entwistle:2023, author={Entwistle, M. T. and Sch{\"a}tzle, Z. and Erdman, P. A. and Hermann, J. and No{\'e}, F.}, title={Electronic excited states in deep variational {M}onte {C}arlo}, journal={Nat. Commun.}, volume={14}, pages={274}, year={2023}, doi={10.1038/s41467-022-35534-5}}

@article{Luscher:1991, author={L{\"u}scher, Martin}, title={Two-particle states on a torus and their relation to the scattering matrix}, journal={Nucl. Phys. B}, volume={354}, pages={531--578}, year={1991}, doi={10.1016/0550-3213(91)90366-6}}

@article{Hansen:2019, author={Hansen, Maxwell T. and Sharpe, Stephen R.}, title={Lattice {QCD} and three-particle decays of resonances}, journal={Ann. Rev. Nucl. Part. Sci.}, volume={69}, pages={65--107}, year={2019}, doi={10.1146/annurev-nucl-101918-023723}, eprint={1901.00483}}

@article{Ceperley:1988, author={Ceperley, D. M. and Bernu, B.}, title={The calculation of excited state properties with quantum {M}onte {C}arlo}, journal={J. Chem. Phys.}, volume={89}, pages={6316--6328}, year={1988}, doi={10.1063/1.455398}}

@article{Davies:1980, author={Davies, K. T. R. and Flocard, H. and Krieger, S. and Weiss, M. S.}, title={Application of the imaginary time step method to the solution of the static {H}artree-{F}ock problem}, journal={Nucl. Phys. A}, volume={342}, pages={111--123}, year={1980}, doi={10.1016/0375-9474(80)90509-6}}

@article{Doriol:2008, author={Joubert Doriol, Lo{\"i}c and Gatti, Fabien and Iung, Christophe and Meyer, Hans-Dieter}, title={Computation of vibrational energy levels and eigenstates of fluoroform using the multiconfiguration time-dependent {H}artree method}, journal={J. Chem. Phys.}, volume={129}, pages={224109}, year={2008}, doi={10.1063/1.3020716}}

@article{Fukushima:1980bvc,
    author = "Fukushima, Kunihiko",
    title = "{Neocognitron: A self-organizing neural network model for a mechanism of pattern recognition unaffected by shift in position}",
    doi = "10.1007/BF00344251",
    journal = "Biol. Cyber.",
    volume = "36",
    number = "4",
    pages = "193--202",
    year = "1980"
}

\end{document}